\documentclass[journal=ancac3,manuscript=article]{achemso}
\usepackage{amsmath}
\usepackage{graphicx}
\usepackage{xcolor}
\usepackage{hyperref}
\usepackage{physics}
\usepackage[version=4]{mhchem}
\usepackage[nameinlink,noabbrev,capitalize]{cleveref}
\usepackage{booktabs}
\usepackage{amssymb}
\usepackage{wrapfig}

\usepackage{soul}
\sethlcolor{yellow}

\title{Dragged or Left Behind: Front--Particle Velocity Competition during Oxide Support Transformation}

\author{Cheng-Yu Chen}
\affiliation{Department of Materials Science and Engineering, University of Pennsylvania, Philadelphia, PA 19104, USA}
\author{Duncan Burns}
\affiliation{Department of Materials Science and Engineering, Northwestern University, Evanston, IL 60208, USA}
\author{Jongbeom Kim}
\affiliation{Department of Materials Science and Engineering, University of Pennsylvania, Philadelphia, PA 19104, USA}
\author{Peter W. Voorhees}
\affiliation{Department of Materials Science and Engineering, Northwestern University, Evanston, IL 60208, USA}
\alsoaffiliation{Division of Engineering and Applied Sciences, California Institute of Technology, Pasadena CA 91125}
\email{p-voorhees@northwestern.edu}
\author{Eric A. Stach}
\affiliation{Department of Materials Science and Engineering, University of Pennsylvania, Philadelphia, PA 19104, USA}
\email{stach@seas.upenn.edu}

\begin{document}

\begin{abstract}

Oxide supports transform on heating through migrating fronts that separate phases of different particle-support adhesion. A front can either carry the supported nanoparticles it meets or pass them by. We follow the same Pt nanoparticles through two successive crystallization fronts of an alumina support, the amorphous-to-$\gamma$ and the $\gamma$-to-$\delta$ transformations, within one continuous \textit{in situ} heating experiment. Under matched external conditions, the first front drags the particles it meets, driving long-range migration and coalescence into fewer, larger particles, while the second passes through them and leaves them in place. We account for both with a single kinetic competition between the front velocity and the particle center-of-mass velocity, in which a particle is dragged when it can keep pace with the front and is left behind when the front outruns it. The $\gamma$-to-$\delta$ front is roughly four times faster and presents a smaller adhesion-energy jump, and both differences favor the left-behind branch. Particle size does not account for the contrast, since small particles comparable to those that migrated readily during the first transformation remain stationary during the second. An analytic interfacial-energy model and phase-field simulations isolate the covarying factors and place both transformations within this one competition. Particles left behind, many of them sitting at boundaries between the $\gamma$-Al$_2$O$_3$ domains formed during the first transformation, show a modest shape change coinciding with the transformation of the support into $\delta$-Al$_2$O$_3$. A transforming support drives particle coalescence through the fronts its particles can keep pace with, and a front that outruns them leaves their arrangement intact.


\end{abstract}

\maketitle

\section{Introduction}

When a moving boundary meets a particle, it either carries the particle with it or passes it by. This choice recurs throughout materials science, and in each setting it is decided by a competition between velocities. A solidification front pushes a foreign particle ahead of it below a critical growth velocity and engulfs it above that velocity.\cite{uhlmann1964interaction,asthana1993engulfment,rempel1999interaction} A migrating grain boundary drags mobile particles, pores, or segregated solute at low velocity and separates from them once its velocity exceeds the maximum they can sustain.\cite{ashby1968dragging,cahn1962impurity,brook1969pore,hsueh1982microstructure} The underlying rule is the same in each case: the object remains with the boundary only while the fastest velocity allowed by its driving force and transport mechanism can match that of the boundary. Because this maximum velocity generally falls with object size, the same boundary can carry small objects and leave large ones behind.\cite{rempel1999interaction,hsueh1982microstructure}

Supported metal nanoparticles face the same choice whenever their support transforms. These particles underpin heterogeneous catalysis, where their performance is eroded at elevated temperatures by sintering through Ostwald ripening and particle migration and coalescence.\cite{dai2018sinter,hansen2013sintering} The particle-support adhesion energy is a central descriptor of sintering resistance,\cite{campbell2002effect,hu2021sabatier} but it is usually treated as a fixed property of a fixed support. Many oxide supports are not fixed at the temperatures where sintering matters. Alumina, the most widely used support, passes on heating through a sequence of metastable transition phases, from amorphous through $\gamma$-, $\delta$-, and $\theta$-Al$_2$O$_3$, before reaching the stable $\alpha$ phase,\cite{levin1998metastable,kovarik2021transition,trueba2005gamma,dragoo1967transitions,nayar2014structural} and each transformation advances as a front separating two phases of different adhesion. Commercial alumina supports are therefore commonly stabilized with additives, most prominently La, together with Ba and Si, which retard sintering and preserve the transition phases to higher temperatures.\cite{schaper1983influence,beguin1991stabilization,arai1996thermal,wang2004dopants} The consequences of this sequence for the supported metal have been assessed mainly through the accompanying loss of support surface area.\cite{xu2012contribution} Viewed instead as a series of moving interfacial-energy boundaries, a transforming support poses a more direct question: does it gather the particles it carries, or leave them where they are?

A supported particle meets such a boundary in a different geometry from previously reported cases. In solidification, a three-dimensional particle is immersed in a three-dimensional melt, and the front pushes it across a thin liquid film whose replenishment by viscous flow limits the pushing velocity;\cite{rempel1999interaction} particles dragged by grain boundaries are likewise embedded in the surrounding matrix. Instead, a supported particle rests on a two-dimensional film, and the front is a line within the support surface that passes beneath the particle and couples to it only through its contact with the support. The particle therefore cannot be engulfed; the counterpart of engulfment is a particle left behind on the surface of the new phase. The driving force comes from the two phases the boundary separates. A particle whose contact line spans two phases of different adhesion is displaced toward the phase of higher adhesion, as established for liquid droplets on wettability gradients\cite{brochard1989motions,chaudhury1992uphill} and for solid inclusions that move by diffusion.\cite{zhang2022migration} Unlike a droplet, a solid particle can respond only by redistributing its mass diffusionally, chiefly by surface diffusion, so its attainable velocity is limited and falls steeply with size.\cite{chen2026crystallizing} We showed that a static interfacial-energy contrast steers supported Pt nanoparticles along deterministic trajectories,\cite{chen2025interfacial} and that the amorphous-to-$\gamma$ front of a crystallizing AlO$_x$ support drags the particles it meets over long distances, driving migration and coalescence.\cite{chen2026crystallizing} That result documents a single outcome and leaves open whether dragging is general to transforming supports or conditional on the front. The support supplies its own test: after the amorphous-to-$\gamma$ front has passed, the same particles meet a second front, $\gamma$-to-$\delta$, with a different velocity and a different adhesion contrast.

Here we follow the same Pt nanoparticles through both fronts within a single continuous \textit{in situ} heating experiment. Temperature, electron dose, and imaging conditions are held fixed, and the particles dragged by the first front serve as their own reference for the second.
The two fronts produce qualitatively different responses: the first drags the particles, and the second leaves them in place. We account for both with a single kinetic competition between the front velocity, $v_{\rm front}$, and the particle center-of-mass velocity, $v_{\rm cm}$, which is bounded by how quickly the particle can redistribute its mass. A particle is dragged when $v_{\rm cm}$ can match $v_{\rm front}$ and is left behind when the front outruns it. When $v_{\rm cm}>v_{\rm front}$, our earlier simulations showed that the particle remains coupled to the front rather than overtaking it, because the driving force vanishes once the particle no longer straddles the boundary.\cite{chen2026crystallizing} Particle size, the usual discriminator in such competitions, does not distinguish the two responses here: small particles comparable to those that migrated readily in the first transformation stay put in the second. We therefore combine an analytic treatment of the entropy production rate with phase-field simulations of diffusional mass redistribution to isolate each factor, and to assess how particle size, atomic mobility, finite front width, and substrate steps modulate $v_{\rm cm}$.

Because a supported particle retains a free surface, the phase it is left on also sets its equilibrium shape. A particle left behind by the $\gamma$-to-$\delta$ front comes to rest on $\delta$-Al$_2$O$_3$, and any change in adhesion across the front changes its equilibrium contact angle through the Young--Dupr\'e relation.
A statistical decrease in the mean particle inverse aspect ratio, coinciding with the rise of the $\delta$-Al$_2$O$_3$ 0,0,12 diffraction intensity, is consistent with such a reshaping, for which dewetting is one possible origin.

In this competition, the particle straddles the front, and the force on it arises from the difference in its adhesion to the two phases on either side of its contact line. The driving force therefore belongs to the two phases the front separates rather than to either phase alone. It changes from one front to the next as a support passes through its transformation sequence, so the same particles can be carried by one front and left behind by the next. Because any boundary separating regions of different adhesion carries such a force, the competition should apply to propagating surface-energy boundaries on supports generally, not only to crystallization fronts.

\section{Results and Discussion}

% the two contrasting responses under matched conditions

To compare how Pt nanoparticles respond to successive crystallization fronts under matched conditions, we captured both transformations within a single continuous \textit{in situ} heating experiment. Heating an amorphous AlO$_x$ film at 800~$^{\circ}$C drives it through the transition-alumina sequence, so the same monolayer of particles encounters the amorphous-to-$\gamma$ and, subsequently, the $\gamma$-to-$\delta$ fronts on the same support and at the same temperature and electron dose (see \nameref{methods}). The internal state of the system does evolve between the fronts, since the first transformation merges the particles into fewer, larger ones and crystallizes the support, a difference we return to below.

\begin{figure}[ht]
    \centering
    \includegraphics[width=\textwidth]{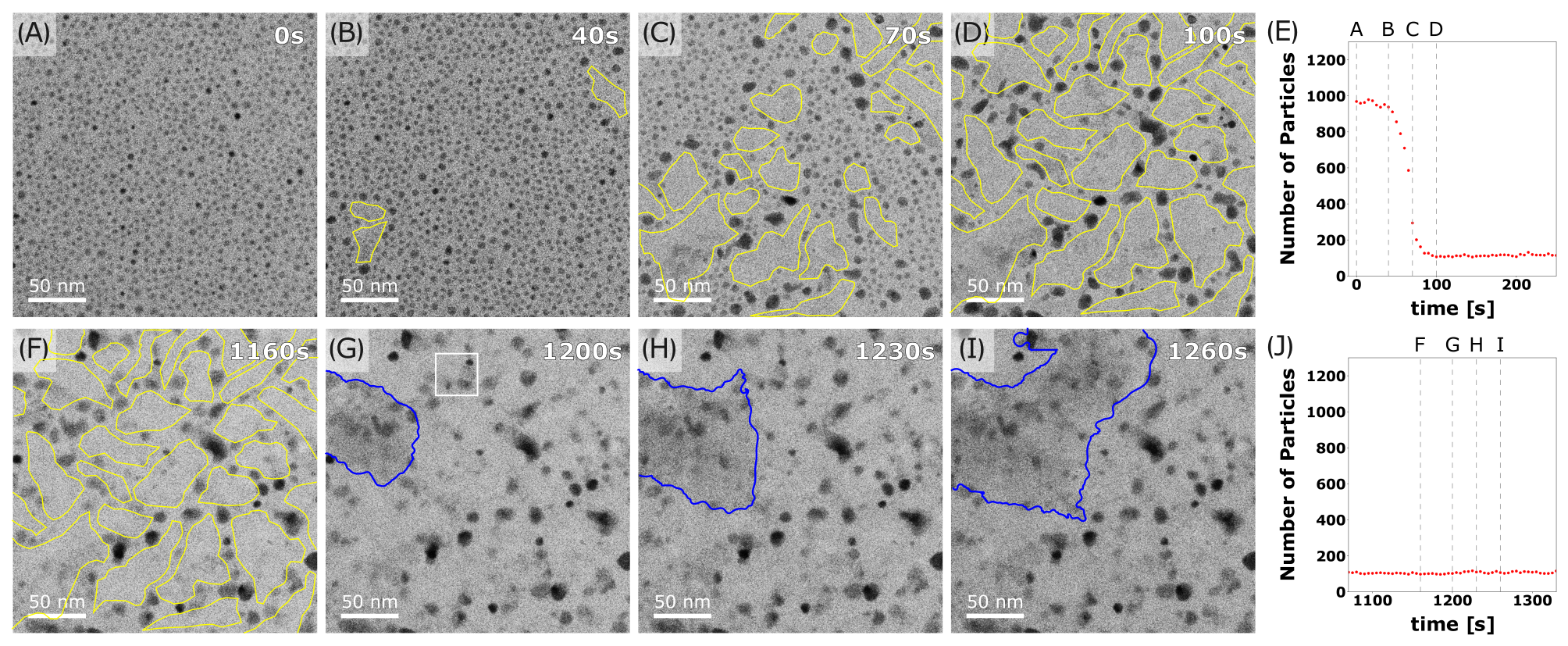}
    \caption{Pt nanoparticle response to two successive crystallization fronts during \textit{in situ} TEM heating on a 20~nm AlO$_x$ support at 800~$^{\circ}$C. (A--D) Bright-field images at 0, 40, 70, and 100~s during the amorphous-to-$\gamma$-Al$_2$O$_3$ transformation; yellow contours outline particle-free regions. (E) Particle number versus time for (A--D); dashed lines mark the panel times. (F--I) Bright-field images at 1160, 1200, 1230, and 1260~s during the secondary front (identified in Figure~\ref{fig2}); yellow contours as in (A--D), blue contours outline the leading edge of the secondary front. The white box in (G) marks the region in Figure~\ref{fig2}. (J) Particle number versus time for (F--I); dashed lines mark the panel times.}
    \label{fig1}
\end{figure}

Figure~\ref{fig1} follows a monolayer of Pt nanoparticles on a 20~nm AlO$_x$ support during \textit{in situ} heating at 800~$^{\circ}$C. The first row (Figure~\ref{fig1}(A--D)) captures the early stage, in which the amorphous-to-$\gamma$-Al$_2$O$_3$ crystallization fronts characterized previously\cite{chen2026crystallizing} propagate across the field of view. As established in that work, these fronts drag the particles they encounter, driving long-range migration and coalescence into larger particles; the yellow contours in Figure~\ref{fig1}(B--D) outline the particle-free regions left in their wake. The particle number falls sharply over the first $\sim$100~s, from approximately 1000 to roughly 100 (Figure~\ref{fig1}(E)), and then plateaus as the particles become immobilized once the support has largely crystallized. This front-dragging behavior is the baseline against which the later evolution is compared. The tenfold reduction indicates that each front swept across many particles before impinging on its neighbors.

At much longer times, the same region undergoes a second transformation. Figure~\ref{fig1}(F), recorded long after the first fronts have passed, shows that the particle-free network they produced (yellow contours) is essentially unchanged: the particles left trapped between the impinged crystalline domains have not moved over the intervening interval, and the particle number has remained near 100 since the first transformation completed (Figure~\ref{fig1}(E)). Beginning near 1180~s, a secondary front distinguished by darker bright-field contrast propagates across the region, its leading edge outlined in blue in Figure~\ref{fig1}(G--I). Its effect on the particles differs markedly from that of the first fronts. The particle number stays essentially constant near 100 throughout (Figure~\ref{fig1}(J)), and the particles hold their positions as the front passes through them, with no detectable migration or coalescence.

To characterize the transformed support, we prepared a cross-sectional lamella by focused ion beam milling \textit{ex situ} from a 10~nm AlO$_x$ film carrying Pt nanoparticles that had been subjected to the same \textit{in situ} heating history at 800~$^{\circ}$C. HRTEM imaging (Figure~S1) shows crystalline regions adjacent to the sintered Pt particles whose fast Fourier transforms are consistent with $\delta$-Al$_2$O$_3$ 246 ($d \approx 0.162$~nm) and $\theta$-Al$_2$O$_3$ 402 ($d \approx 0.177$~nm), while the particles index to face-centered-cubic Pt ($d \approx 0.226$~nm, 111). In cross-section, the alumina remains a continuous layer on the SiN$_x$ membrane at approximately its as-deposited thickness, with no localized thickening and no detachment from the substrate (Figure~S2; energy-dispersive X-ray maps confirm the alumina-on-SiN$_x$ layer structure). The advancing darkening seen in the \textit{in situ} images is therefore not accompanied by any thickening or delamination of the film, consistent with the contrast arising from the crystallographic transformation rather than from a change in film thickness or continuity. The same crystallization sequence applies to the 20~nm film.\cite{chen2026crystallizing} Given that $\gamma$-Al$_2$O$_3$ is the product of the first transformation\cite{chen2026crystallizing} and $\delta$-Al$_2$O$_3$ is the next phase in the crystallization sequence reported for vapor-deposited alumina films,\cite{dragoo1967transitions,nayar2014structural} the lamella is consistent with the secondary fronts being the transformation of $\gamma$- to $\delta$-Al$_2$O$_3$, with a minor $\theta$-Al$_2$O$_3$ component.

\begin{figure}[ht]
    \centering
    \includegraphics[width=\textwidth]{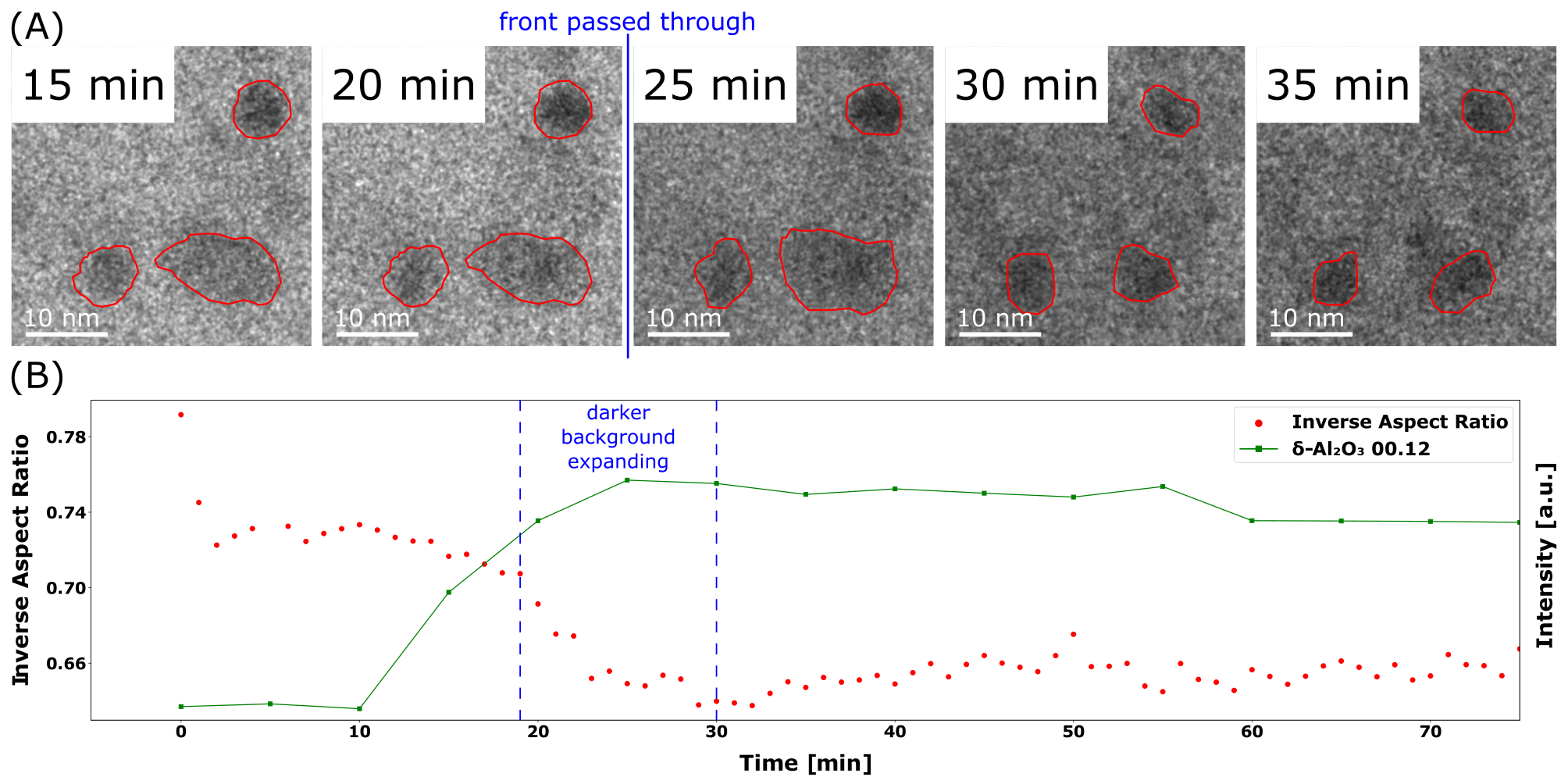}
    \caption{Particle shape change and transformation of the support into $\delta$-Al$_2$O$_3$ during the secondary transformation. (A) Magnified view of the boxed region in Figure~\ref{fig1}(G) at 15, 20, 25, 30, and 35~min, from the same \textit{in situ} experiment; red contours mark representative particles and the vertical lines mark the passage of the secondary front. (B) Mean inverse aspect ratio of all tracked particles (left axis) and intensity of the $\delta$-Al$_2$O$_3$ 0 0 12 reflection, labeled 00.12 (right axis, Figure~S3), versus time; dashed lines bracket the interval over which the darker background expands. SAED intensities are from a separate experiment under identical conditions and are plotted against time at 800~$^{\circ}$C.}
    \label{fig2}
\end{figure}

% identification of the second front as gamma-to-alpha and the confinement-limited dewetting that follows

To follow the second transformation as it passes through the particles, we examined a magnified view of the boxed region of Figure~\ref{fig1}(G) (Figure~\ref{fig2}(A)), taken from the same \textit{in situ} experiment. The secondary front passes through the tracked particles between the 20 and 25~min frames: Figure~\ref{fig1}(H, I) shows it reaching the boxed region near 1230~s and passing beyond it by 1260~s. Two changes set in only after the front has passed through the particles. The background darkens as the contrast associated with the front spreads across the field of view, and the tracked particles change shape, with a slight apparent decrease in projected area for these particles between the frames before and after the front. Throughout, the particles do not translate, including the smallest particle in the field, so the changes are confined to their shape and size rather than their position. A diffuse curved band of darker contrast links the tracked particles and is present across the frames; we attribute it to the crystallized support rather than to a metal connection, as these particles came to rest near a $\gamma$-Al$_2$O$_3$ domain boundary during the first transformation. How that boundary contrast evolves through the $\gamma$-to-$\delta$ transformation is not fully resolved from these plan-view images, though the particles themselves remain discrete and stationary as the front passes. Because these are plan-view projections, they constrain but do not fully determine the underlying three-dimensional morphology, which we address below.

To quantify the shape change and tie it to the phase transformation, we tracked the mean inverse aspect ratio of the particles over the full heating period (Figure~\ref{fig2}(B); see \nameref{methods}). It evolves in two stages separated by plateaus: it decreases over the first $\sim$3~min and then holds steady until $\sim$19~min, decreases a second time between $\sim$19 and $\sim$30~min, and stabilizes again thereafter. The initial decrease reflects the coalescence driven by the first amorphous-to-$\gamma$ fronts, which merges particles into the larger, elongated necked and dumbbell-like morphologies characteristic of coalescence and drives the sharp drop in particle number over the first $\sim$100~s in Figure~\ref{fig1}(E).\cite{lehtinen2001effect} The second decrease coincides in time with the passage of the secondary front and the expansion of the darker contrast it produces, the same front identified in Figure~\ref{fig1}(F--I). To identify the phase responsible, we acquired time-resolved SAED in a separate experiment under identical conditions (see \nameref{methods}), a 20~nm AlO$_x$ film carrying Pt nanoparticles held at 800~$^{\circ}$C for 100~min, and examined the radially integrated profiles (Figure~S3). The 400 reflection of the spinel-type support splits into the doublet characteristic of $\delta$-Al$_2$O$_3$, the tetragonal superstructure formed by tripling the $\gamma$-Al$_2$O$_3$ spinel cell,\cite{tsybulya2003new} in which the 0,0,12 reflection emerges as a shoulder on the 400 reflection.\cite{dragoo1967transitions,nayar2014structural} The support then consists predominantly of $\delta$-Al$_2$O$_3$, with a minor $\theta$-Al$_2$O$_3$ component (402 reflection), and no reflections attributable to $\alpha$-Al$_2$O$_3$ are detected, consistent with reports that vapor-deposited alumina films form $\alpha$-Al$_2$O$_3$ only after far longer anneals at higher temperatures.\cite{dragoo1967transitions,nayar2014structural} A sharp reflection at $d \approx 0.136$~nm is consistent with Si 400, likely from beam-induced crystallization of the underlying SiN$_x$ membrane, as observed previously.\cite{chen2025interfacial} We extracted the intensity of the $\delta$-Al$_2$O$_3$ 0,0,12 shoulder from these profiles. Plotted against time at 800~$^{\circ}$C (Figure~\ref{fig2}(B)), the 0,0,12 intensity begins to rise at $\sim$15~min, within one SAED sampling interval of the second decrease and the darkening of the background. A small lead is expected, because the SAED data, from a separate experiment, average over a larger area than the cropped field of view, whereas in the imaging experiment the secondary front enters the cropped field from the left at $\sim$19~min, after transforming the surrounding film (see \nameref{methods}). The transformation of the support, the contrast change, and the shape change therefore fall within the same time window. This concurrence is consistent with the advancing contrast being the transformation of $\gamma$- to $\delta$-Al$_2$O$_3$. After $\sim$55~min, the 0,0,12 intensity decreases slightly; partial conversion of $\delta$- to $\theta$-Al$_2$O$_3$, the next step in the transition sequence,\cite{dragoo1967transitions,nayar2014structural} could contribute, consistent with the $\theta$-Al$_2$O$_3$ 402 reflection becoming more pronounced at later times (Figure~S3(a)). Any change in adhesion across the $\gamma$-to-$\delta$ front would alter the equilibrium contact angle of the particles it leaves behind, and reshaping toward a more dewetted configuration is therefore one possible origin of the shape change that accompanies $\delta$-Al$_2$O$_3$ formation. We do not treat it as the sole cause, since the local domain boundaries and steps left by the first transformation may also influence how each particle reshapes and how that reshaping appears in projection. The observed response is nonetheless limited. Some particles swept by the secondary front, including those in Figure~\ref{fig2}(A) and others in Movie~S1, show an apparent decrease in projected area. Across the tracked population, however, the projected area shows no statistically clear trend. Because these are two-dimensional projections of three-dimensional particles, a change in contact angle alters the projected area only weakly, so the change is visible in some particles but not resolved statistically. Particles sitting at the former $\gamma$-Al$_2$O$_3$ domain boundaries may also be restricted in how they reshape. The evidence for a shape change across the population is instead carried by the second decrease in inverse aspect ratio.
We therefore read this second decrease, coincident with the rise in 0 0 12 intensity and the expansion of the darker contrast, as a reshaping of the particles in step with the transforming substrate beneath them.

% exclusion of size as the discriminator and identification of v_front and ΔW as the co-varying factors

With the secondary fronts assigned to the $\gamma$-to-$\delta$ transformation and linked to a shape change, we can ask what sets the contrasting particle response in the two transformations. Particle size can be excluded directly. By the time the secondary fronts arrive, coalescence during the first transformation has left a population dominated by larger particles, and one might attribute their immobility simply to size, since the characteristic migration velocity falls steeply as particles grow, owing to its dependence on the particle surface curvature ($v^{*} \propto 1/R^{2}$).\cite{chen2026crystallizing} Comparing the particle size distributions before heating and immediately before the secondary fronts arrive (Figure~S4) confirms that, although the distribution broadens toward larger sizes as expected from coalescence, a substantial population of small particles persists. These surviving small particles are comparable in size to those that migrated readily during the first transformation, yet they remain stationary as the secondary fronts pass. Their immobility therefore cannot stem from the size increase produced by coalescence, and particle size does not account for the contrasting response.

Front velocity, by contrast, differs markedly between the two transformations. For the amorphous-to-$\gamma$ transformation, whose fronts are not consistently resolved in bright-field contrast but were confirmed by 4D-STEM, we estimate the front velocity from the particles it drags, which by definition move with it ($1.28 \pm 0.48$~nm\,s$^{-1}$, mean $\pm$ s.d. of five particles).\cite{chen2026crystallizing} The $\gamma$-to-$\delta$ front leaves particles behind but is visible directly, so its velocity is measured from the advancing contrast: tracking the leading edge of a representative secondary front across Figure~\ref{fig1}(G--I) gives $\langle v_{\rm front}\rangle \approx 5.19 \pm 0.24$~nm\,s$^{-1}$ (linear fit; Figure~S5), roughly four times faster. The two transformations differ not only in front velocity but also in the adhesion-energy difference across the front, $\Delta W^{ad}$, the jump in work of adhesion between the phase ahead of the front and the phase left behind. It is this difference, rather than the absolute adhesion of either phase, that sets the configurational driving force for center-of-mass motion: through the Young--Dupr\'e relation, the particle surface energy cancels and the force scales with $\Delta W^{ad}$. Across the amorphous-to-$\gamma$ front, the work of adhesion of Pt decreases from 1.15~J~m$^{-2}$ on amorphous AlO$_x$\cite{berdova2013} to 0.69--0.83~J~m$^{-2}$ on $\gamma$-Al$_2$O$_3$,\cite{Zhang2013} a jump of 0.3--0.5~J~m$^{-2}$.\cite{chen2026crystallizing} No work of adhesion has been reported for Pt on $\delta$-Al$_2$O$_3$. Because $\delta$-Al$_2$O$_3$ forms by ordering of cations and vacancies within the fcc oxygen sublattice it shares with $\gamma$-Al$_2$O$_3$,\cite{levin1998metastable} and Pt bonds to transition aluminas through O-terminated interfaces,\cite{clauser2024atomic} the adhesion contrast across the $\gamma$-to-$\delta$ front is expected to be smaller than that across the amorphous-to-$\gamma$ front, so it provides a weaker driving force.
The experiment cannot vary the front velocity and adhesion-energy jump independently, so we turn to phase-field simulations that isolate each factor in turn, together with particle size, mobility, and substrate roughness, below.

% Showing the new equation with additional diffusion terms

A complete picture describing the motion of our nanoparticles requires a high-dimensional characterization of the energy landscape. The movement of the crystallization front is influenced by the nearby particle distribution and inhomogeneities in the substrate. Meanwhile, the nanoparticles are driven in the direction of the crystallization front. Particle motion therefore depends on both the front and the substrate. We derive an expression for $v_{\rm cm}$ that separates these contributions and is consistent with our observations. To keep the problem tractable, we make three approximations. First, the crystallization front velocity is constant and only weakly affected by the supported nanoparticles, so that the substrate is treated as homogeneous. We thus assume that long-range interactions generated by the supported nanoparticles, such as stresses, are negligible. Our second approximation is that nanoparticle shape and solid-vapor surface area remain constant during incremental motion. This allows for an analytical approximation for the migration velocity, and experiments on the Pt-alumina system suggest minor shape changes. Our final assumption is that the substrate height remains constant as the crystallization front sweeps across the substrate.

\begin{figure}[ht]
    \centering
    \includegraphics[width=\textwidth]{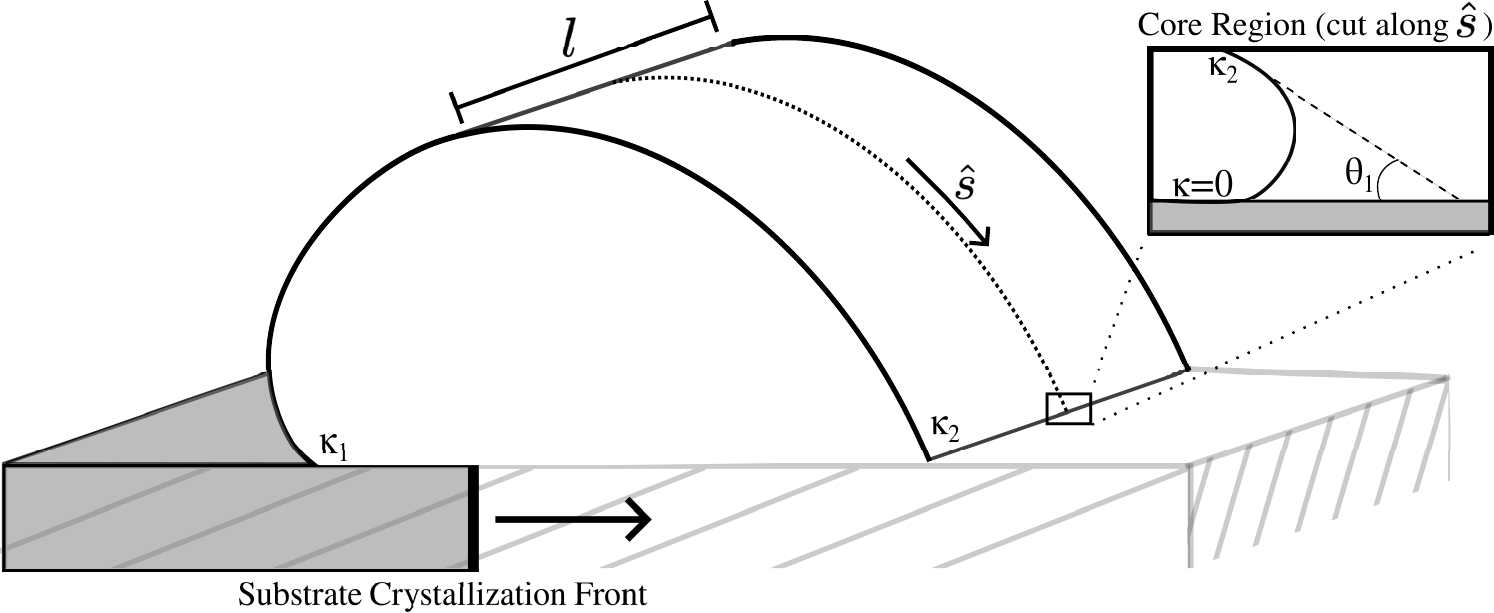}
    \caption{Schematic of the cylindrical segment geometry used for model construction.}
    \label{math_fig1}
\end{figure}

We consider the initial value problem of the reversible translation of an isothermal, infinite cylindrical segment straddling two different substrates. As the geometry translates, the global entropy production rate ($\partial S/\partial t$) must be positive. If $\partial S/\partial t = 0$, we can build a constitutive relation between rigid-body translation velocity ($v_{\rm cm}$), as in our previous work, and local entropy production rates.\cite{chen2025interfacial} Mathematical details and assumptions are provided in section \ref{sec_m_theory}, resulting in,
\begin{equation}\label{eqn_junk}
    \begin{split}
        & v_{\rm cm}\left(\Delta W^{ad} + G(\epsilon, \delta)\right) = \frac{(\gamma^{v}_{NP})^2 |M_{\text{surf}}|}{\epsilon}\left(\kappa_1^2 + \kappa_2^2\right) + |M_{\text{surf}}|\frac{(\gamma^{v}_{NP})^2(\kappa_2 - \kappa_1)^2}{L} + I_{\text{bulk},s} + I_{\text{bulk},v},
    \end{split}
\end{equation}
linking the accretion rate on the left-hand side to the local entropy production rates on the right, expressed in terms of particle-vapor surface energy, $\gamma^{v}_{NP}$, and surface mobility, $M_{\text{surf}}$. The bulk contributions, $I_{\text{bulk},s}$ and $I_{\text{bulk},v}$ are as defined in the \nameref{sec_m_theory} section. On each side, terms are arranged in increasing order of $\epsilon$, a regularization length introduced at the contact point. $G(\epsilon, \delta)$ is left as some function of how contact and triple junctions are treated and is outside of scope for the current work. At equilibrium, where the curvatures, $\kappa_1 = \kappa_2$, the adhesion energy difference, $\Delta W^{ad}\rightarrow0$, and the regularization region must be balanced by the bulk density flows, or $\gamma^{v}_{NP}$ need be expanded to higher orders in curvature. For macroscopic particles, the curvature scales inversely with particle radius, $\kappa \propto 1/R$. When $R \gg \epsilon$, the first term dominates Eq.~\ref{eqn_junk}. Corner effects then appear to be responsible for particle migration. However, in this regime Eq.~\ref{eqn_junk} must be complemented with higher order terms in Eq.~\ref{eqn_expand} thereby accounting for {\it e.g.} tri-junction drag. At the nanoscale, $R/\epsilon = \mathcal{O}(1)$, and the particle motion can be affected by every contribution in Eq.~\ref{eqn_junk}.

We cross-validate the analysis by direct simulation, which also describes more complex geometries and transient kinetics. We use phase-field methods that capture atomic self-diffusion with three distinct field variables: an order parameter ($\phi(x)$), a density field ($\rho(x)$), and a substrate field ($\psi(x)$). For simplicity, an isotropic free energy is used in our simulations, resulting in a spherical cap at equilibrium for our nanoparticles. Further details of the phase-field model are provided in the \nameref{sec_PF_sim} section. We initialize the field profiles as a two-dimensional solid circular cap supported on a single substrate with a contact angle near the equilibrium value. There is a rapid initial transient as the free energy is minimized inside the diffuse interface. A different substrate-particle adhesion energy surface is swept out underneath the particle. The system evolves to a shape qualitatively similar to our schematic hypothesis of Figure~\ref{math_fig1}. This initial evolution is dictated by rapid movement of the solid-vapor interface through the $\phi$ field. Further motion is governed by mass diffusion.

\begin{figure}[ht]
    \centering
    \includegraphics[width=\textwidth]{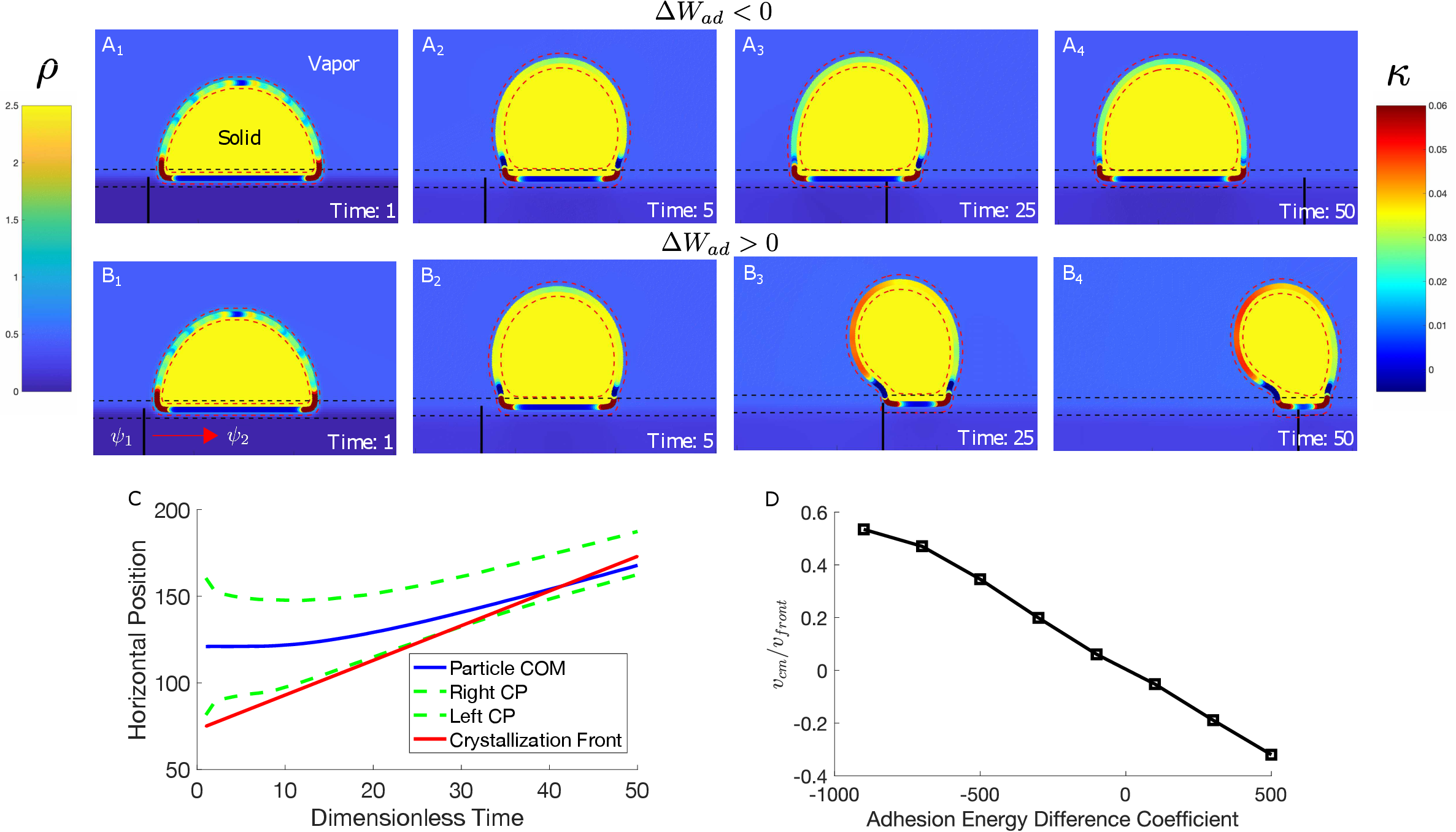}
    \caption{(A$_i$, B$_i$) Time snapshots of particle motion for varying adhesion-energy differences. Snapshots (A$_i$) have $\Delta W^{ad}<0$, while (B$_i$) have $\Delta W^{ad}>0$. (C) Time-dependent horizontal position of different nanoparticle features, {\it e.g.}, the contact points (CP). The time series in (C) corresponds to the simulation captured in (B$_i$). (D) Maximum nanoparticle velocities relative to the preset adhesion-energy difference coefficient, as detailed in the \nameref{sec_PF_sim} section.}
    \label{math_fig2}
\end{figure}

A weakly interacting crystallization front is emulated as a sharp boundary between two regions of different adhesion energy. The crystallization front location is updated at fixed intervals to capture steady-state front migration. Snapshots of particle motion for two different values of $\Delta W^{ad}$ are shown in Figure~\ref{math_fig2}(A,B). The vertical black line denotes the crystallization front position. The positions of the geometric centroid, the contact points, and the front are tracked in time in Figure~\ref{math_fig2}(C). Between $t=1$ and $t=5$, an initial transient period is apparent as the contact points establish their preferred contact angles. As the front approaches the contact point, the particle develops a surface curvature gradient. Center-of-mass motion subsequently occurs in the direction of higher adhesion energy. Consistent with our analysis in the \nameref{sec_m_theory} section, Figure~\ref{math_fig2}(D) shows a linear relationship between the ratio of center-of-mass velocity to front velocity and $\Delta W^{ad}$.

% Relative velocity differences go here. -> Competition of time scales.
% Explain as a mechanistic conclusion about relative speeds of microscopic transfer compared to how fast the macroscale can relax to a basin. If left behind, the particle becomes trapped in a given state, unable to ...

\begin{figure}[ht]
    \centering
    \includegraphics[width=\textwidth]{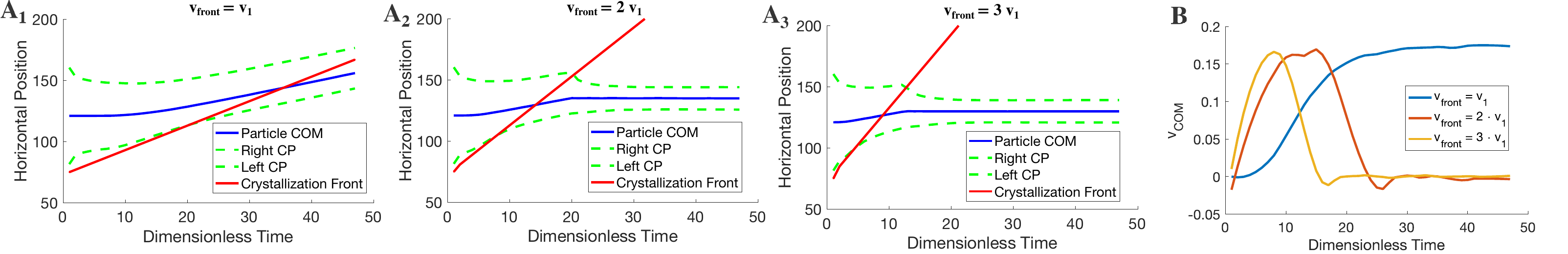}
    \caption{(A$_i$) Time-dependent horizontal positions of the crystallization front, contact points (CP), and particle center of mass for three different front velocities. (B) Center-of-mass velocity for each of (A$_i$).}
    \label{math_fig3}
\end{figure}

There is a kinetic competition at play as the particle responds to the moving crystallization front. For a fixed $\Delta W^{ad}$, Figure~\ref{math_fig3} highlights how increasing the crystallization front velocity affects particle motion. There are two regimes of particle mass redistribution: an initial transient that establishes a curvature gradient along the particle, and a subsequent mass flow that shifts the particle center of mass at a near steady-state velocity. A slower crystallization front allows sufficient time for the particle to attain, at maximum, the velocity of the crystallization front. If the front outpaces particle mass redistribution, the particle will eventually be left on a homogeneous substrate. In that case, the particle's shape will relax to a constant curvature (neglecting the contact point core regions), and no driver for particle motion will remain. This dichotomy in time response resembles the classic demonstration of a tablecloth pulled out from beneath a glass, where interfacial friction tugs the glass. A slow pull carries the glass along (stick), while a fast pull leaves it behind (slip).

The kinetic competition developed in the \nameref{sec_m_theory} section provides a mechanistic picture of directed nanoparticle migration. Differences in front velocity and in adhesion-energy jump are two possible variables affecting the nanoparticle migration character in the amorphous-to-$\gamma$ and $\gamma$-to-$\delta$ transformations. The \nameref{sec_m_theory} section also suggests other candidate mechanisms. Since the mathematical framework is built around equilibrium or steady-state mass distributions, transient kinetics may also arise at, {\it e.g.}, contact-point core regions. Other possible causes are worth discussing, namely nanoparticle size effects, finite-width crystallization front interfaces (Figure~S7), mobility variations (Figure~S8), and surface roughness.

\begin{figure}[ht]
    \centering
    \includegraphics[width=\textwidth]{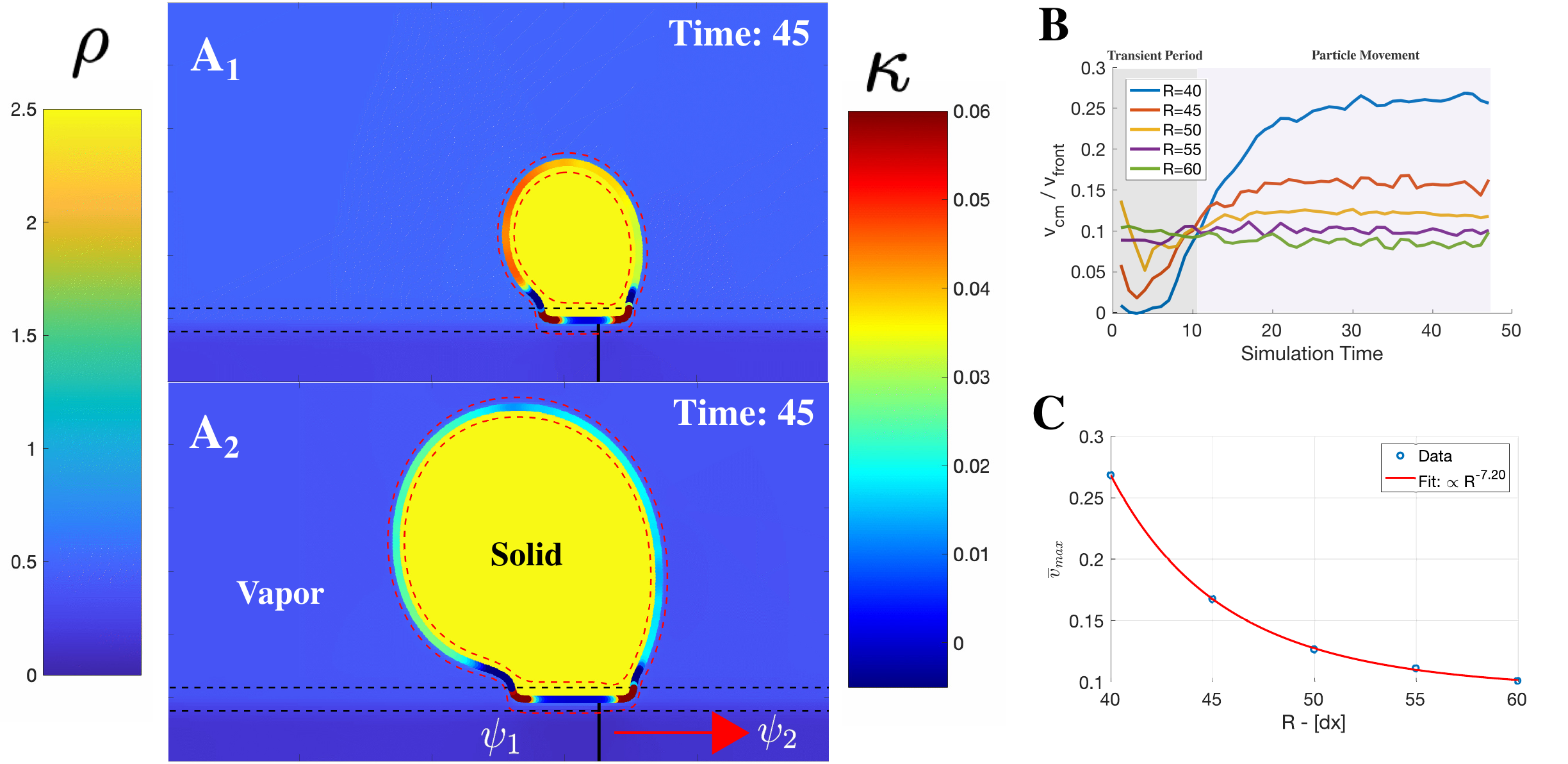}
    \caption{(A$_i$) Simulation domain for two different particle radii ($R=40$ and $R=60$). (B) Time-dependent center-of-mass velocity for varying particle radius. (C) Radius dependence of the extracted steady-state center-of-mass velocity.}
    \label{math_fig4}
\end{figure}

The \nameref{sec_m_theory} section indicates a strong dependence on particle radius, since, in the case of surface diffusion, mass must migrate along the particle from one contact point to the other. As nanoparticles grow, the effective redistribution velocity decreases. This trend is recovered in simulation (see Figure~\ref{math_fig4}), with an especially strong radius dependence. The scaling differs from theory owing to a combination of transient mass dynamics along and through the particle arising from, {\it e.g.}, Gibbs--Thomson effects. We expect such transient dynamics to play a role in our experiment because of the limited control over the crystallization front, since the analysis in the \nameref{sec_m_theory} section holds only near steady state and equilibrium.

In the context of our experiments, the size distribution is broader and shifted to larger sizes by the time the $\gamma$-to-$\delta$ front arrives. However, a comparison of similar-sized particles in the two transformations (Figure~S4) still shows the same contrast in migration response. Aside from the front velocity, adhesion-energy jump, and particle size, another mechanism may therefore be at play. For the secondary ($\gamma$-to-$\delta$) transformation, the majority of particles are distributed at impingement points, where different $\gamma$ domains grew into each other. Each $\gamma$ domain can be differently oriented, thereby generating a potential grain boundary at the impingement point. This substrate interface can modify the effective crystallization front width and the adhesion-energy gradient driving particle motion. This grain boundary not only introduces spatially varying adhesion energies but can also introduce surface roughness from, {\it e.g.}, grain-boundary grooving,\cite{Mullins1958} which, by analogy with grain-boundary migration, can similarly affect the nanoparticle migration character.\cite{Novick2010} Contrast variations in the micrographs are suggestive of the development of such substrate roughness, which may at late stages result in substrate dewetting and nanoparticles falling through the developing holes.\cite{Thompson2012}

\begin{figure}[ht]
    \centering
    \includegraphics[width=\textwidth]{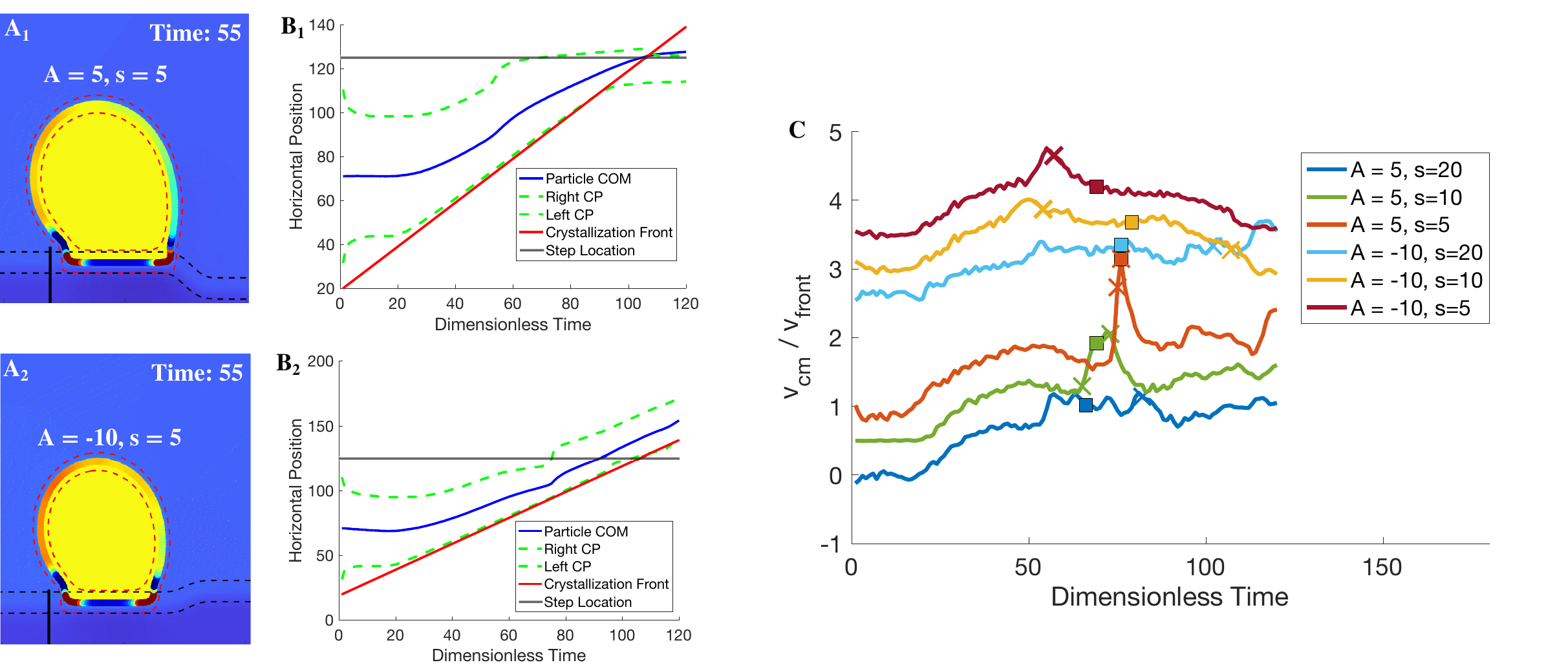}
    \caption{(A$_i$) Simulation domain for a descending/ascending substrate step. (B$_i$) Time dependence of the relative horizontal positions of key geometric features. (C) Waterfall plot of the center-of-mass velocity, shifted vertically by $0.5$ and $1.0$. Cross markers denote when the nanoparticle first passes the maximum position of the step profile's second derivative. Square markers denote when the nanoparticle first passes the center of the step profile.}
    \label{math_fig7}
\end{figure}

The developing geometry during dewetting and grain boundary impingement can be complex. To illustrate the effects of substrate roughness on nanoparticle migration, we consider an isolated ascending or descending step. The physics of adsorption at a step edge is approximated in our phase-field model as discussed in the \nameref{sec_PF_sim} section. The substrate-particle coupling introduces an asymmetry that emulates the classic Ehrlich--Schwoebel barrier for adatom motion. In continuum theories, this migration effect is tied, to lowest order, to the substrate curvature. A substrate step is initialized via $h = \frac{A}{2}\Big(1 - \tanh\big(\frac{x-x_{\text{step}}}{s}\big)\Big)$, for which the curvature is modifiable through $A$ and $s$. In Figure~\ref{math_fig7}, simulations of nanoparticle front migration corroborate the migration asymmetry for a diffuse descending/ascending step edge. The truncation of the substrate-particle coupling coefficients allows only qualitative agreement. Nonetheless, such complex roughness-particle couplings may be a contributing effect when comparing the amorphous-to-$\gamma$ and $\gamma$-to-$\delta$ transformations.

Beyond the factors that set $v_{\rm cm}/v_{\rm front}$, the competition indicates how a support that must transform can be handled in practice. In our experiment, the faster $\gamma$-to-$\delta$ front left the particles in place, whereas the slower amorphous-to-$\gamma$ front, which they could follow, reduced the particle count by an order of magnitude; a transforming support is therefore least damaging to the particles it carries when its fronts outrun them. Three routes follow. The first avoids the competition entirely: a support carried through its mobile transformations before the metal is deposited presents no front to the particles at all. The second limits how far a front travels rather than how fast: the density of nucleation sites sets how far any one front advances before impinging on its neighbors, and thus how far a particle can be dragged. Because dragging merges particles only when a domain spans more than the interparticle spacing, a higher nucleation density should limit coalescence even for particles that keep pace, and seeding is an established means of raising the nucleation density during alumina phase transformations.\cite{kumagai1985controlled,shelleman1986alpha} The third acts on both sides of the competition at once: dopants that shift the transformation pathway, including the additives used to stabilize commercial supports, alter the front velocity and the adhesion contrast together, though we have not tested this here.\cite{beguin1991stabilization} Each route concerns where particles end up during the transformation itself, a shorter interval than the aging times over which catalyst dispersion is usually assessed. Post-mortem measurements that integrate over long isothermal aging have found the support transformation to contribute little to metal sintering,\cite{xu2012contribution} but a transient, front-localized channel of the kind described here would not be resolved by such measurements.

\section{Conclusions}

We followed the same Pt nanoparticles through two successive crystallization fronts of a single alumina support, the amorphous-to-$\gamma$ and the $\gamma$-to-$\delta$ transformations, within one continuous \textit{in situ} heating experiment, and paired this with an analytic interfacial-energy model and phase-field simulations. Under matched external conditions, the first front drags the particles it meets, driving long-range migration and coalescence into fewer, larger particles, while the second passes through them and leaves them stationary.

We account for both outcomes with a single kinetic competition between the front velocity, $v_{\rm front}$, and the particle center-of-mass velocity, $v_{\rm cm}$. A particle is dragged when it can keep pace with the front and is left behind when the front outruns it. The two transformations fall on opposite sides of this competition, consistent with the $\gamma$-to-$\delta$ front being faster and presenting a smaller adhesion-energy jump than the amorphous-to-$\gamma$ front, with both differences acting in the same direction. Particle size does not set the contrast, since small particles comparable to those that migrated in the first transformation stay put in the second. Particles left behind on the newly formed $\delta$-Al$_2$O$_3$, many of them sitting at boundaries between $\gamma$-Al$_2$O$_3$ domains, show a modest shape change, for which dewetting is one possible origin, though dewetting itself is not directly imaged.

An analytic treatment of the entropy production rate reduces this competition to a center-of-mass velocity governed by the adhesion-energy jump, the particle curvature, and the atomic mobility, with contact-point corner terms that dominate for large particles and surface, vapor, and bulk transport terms that become comparable to them at the nanoscale. Phase-field simulations that resolve the coupled order-parameter, density, and substrate fields cross-validate this picture beyond its steady-state assumptions, reproducing the direction of the size dependence and capturing transient kinetics and more complex geometries, including finite front widths, spatially varying mobility, and substrate steps. These factors enter through $v_{\rm cm}$ and modulate the same competition rather than replacing it.

A transforming support therefore acts on the particles it carries. Whether it gathers them or leaves their arrangement intact depends on the ratio $v_{\rm cm}/v_{\rm front}$: the front velocity responds to the transformation conditions of the support, and $v_{\rm cm}$ to particle size, mobility, and adhesion to the phases the particle spans.

For catalyst design, these results treat the transformation of a support as a processing step in its own right rather than only as a loss of surface area. Calcination, activation, and stabilization protocols can be assessed by whether the fronts they produce outrun the supported particles, a criterion that requires only the front velocity and the particle mobility, both accessible by \textit{in situ} microscopy. Because the competition depends only on a moving boundary between regions of different adhesion, the same criterion should extend to other transforming supports and to any system in which a surface-energy boundary sweeps beneath supported particles.

% Summary.

% Bullet points of the mechanism and experiment.

% Theory developed, transient kinetics and more complex geometries captured through PF simulation.

% Some illustrations of ways to control the behaviour.

% What is the key significance of the work.

\section{Methods}\label{methods}

\subsection{AlO$_x$ Thin Film Deposition}

Amorphous alumina (AlO$_x$) thin films were deposited onto \textit{in situ} heating chips bearing SiN$_x$ membranes (Hummingbird Scientific\cite{hummingbird}) in a Kurt J.\ Lesker PVD~75 electron-beam evaporation system, as described previously.\cite{chen2026crystallizing} To keep the copper electrodes on the heating chips free of alumina, which could otherwise compromise electrical contact during \textit{in situ} operation, the deposition flux was directed through a shadow mask that exposed only the window region of each chip. The chamber was pumped for approximately 1~h to a base pressure on the order of $10^{-6}$~Torr prior to deposition. Alumina source material (Al$_2$O$_3$, 99.99\% purity, 1--2.5~mm pieces; Kurt J.\ Lesker) was evaporated with the substrate rotating at 20~rpm, and the deposition rate was held at 0.1~nm\,s$^{-1}$ under quartz crystal microbalance monitoring. The nominal film thickness was 20~nm for the \textit{in situ} heating experiments and 10~nm for the cross-sectional lamella.

\subsection{Synthesis of Pt Nanoparticles}

Pt nanoparticles were prepared by a solvothermal route adapted from our previous report,\cite{chen2025interfacial} which in turn followed the procedure of Yang \textit{et al.}\cite{Yang2023} Briefly, 0.5~mmol of platinum(II) acetylacetonate (Pt(acac)$_2$) was combined in a 50~mL three-neck flask with 10~mL of octadecene (ODE), 0.5~mL of oleylamine (OLAm), and 0.5~mL of oleic acid (OAc). The mixture was degassed on a Schlenk line at 120~$^{\circ}$C for 15~min, then placed under an N$_2$ atmosphere and heated to 185~$^{\circ}$C, at which point 10~$\mu$L of iron(0) pentacarbonyl (Fe(CO)$_5$) was rapidly injected. The reaction was held at 190~$^{\circ}$C for 1~h and allowed to cool to room temperature. The product was isolated by centrifugation using isopropanol (IPA) as the antisolvent and redispersed in 10~mL of hexane. The resulting particles were monodisperse with an average radius of $R \approx 2$~nm. Dendrimer ligand coatings promoted defined interparticle spacing during self-assembly, providing sufficient separation to minimize overlap during TEM imaging and to facilitate particle identification and tracking.

\subsection{\textit{In situ} TEM Experiments}

The nanoparticle dispersion was drop-cast onto the AlO$_x$-coated heating chips, which were then dried overnight at room temperature in a desiccator under continuous pumping to remove residual solvent. Before heating, the chips were plasma-cleaned in O$_2$ over two 20~s cycles at a forward power of 25~W to remove the ligands and minimize ligand-induced suppression of the sintering onset.\cite{Ristau2009, Cortie2013} The cleaned chips were loaded into a Hummingbird Scientific heating holder and inserted into a JEOL F200 S/TEM operated at 200~kV.

For real-time imaging, the sample was heated to 800~$^{\circ}$C in 50~$^{\circ}$C increments, and image sequences were acquired every 5~s over 100~min with a Gatan OneView detector at 4k resolution. The beam was held at a fixed brightness setting throughout, and the beam current was measured with a Faraday cup positioned at the hard X-ray aperture. Because the emission current decreases gradually over the experiment, from approximately 14.5~$\mu$A at the start to 12.5~$\mu$A after 100~min, the beam current at the specimen decreases correspondingly from approximately 39.6~nA to 38.9~nA. The illuminated specimen area was approximately 85.8~$\mu$m$^2$, corresponding to an electron dose rate that varied from approximately 28.8 to 28.3~e$^-$\,\AA$^{-2}$\,s$^{-1}$ over the 100~min heating period. The images in Figures~\ref{fig1}, and all particle segmentation and tracking, are cropped to a $2400 \times 2400$~pixel region of the $4096 \times 4096$~pixel frames; the secondary front enters this region from the left, so it reaches the analyzed area after first appearing elsewhere in the field of view.

For the \textit{in situ} selected-area electron diffraction (SAED) experiments, the sample was likewise heated to 800~$^{\circ}$C in 50~$^{\circ}$C increments. Once 800~$^{\circ}$C was reached, SAED patterns and corresponding images were acquired every 5~min for 100~min. To reproduce the continuous electron-beam exposure of the real-time imaging experiments, the microscope was switched to image mode during each 5~min interval between SAED acquisitions under the same fixed-brightness conditions. Each SAED pattern used a short exposure of approximately 10~s.

\subsection{Automated Particle Segmentation and Tracking}

Image segmentation and particle tracking were performed with an unsupervised convolutional neural network (CNN) pipeline.\cite{Horwath2020,Vyas2022} The raw images were first denoised with a Gaussian filter. For each dataset, 250 cropped images were drawn at random from the approximately 1200 acquired frames to form the training set for the autoencoder. Each image was divided into non-overlapping 512~$\times$~512 pixel tiles, and the training set was augmented by rotating each tile by 90$^{\circ}$, 180$^{\circ}$, and 270$^{\circ}$. A U-Net-based unsupervised CNN was retrained for each dataset and implemented in PyTorch\cite{Paszke2017} to segment the filtered images. Particle sizes, positions, and aspect ratios were extracted from the resulting binary masks using the connected-components routine in scikit-image.\cite{VanderWalt2014}

\subsection{Cross-Sectional Lamella Preparation}

The cross-sectional lamella was prepared from a 10~nm AlO$_x$ film carrying Pt nanoparticles that had been subjected to the same \textit{in situ} heating history at 800~$^{\circ}$C, using a Xe-plasma focused ion beam instrument (S8000X; Tescan). The preparation sequence is summarized in Figure~S6. To distinguish the Pt nanoparticles supported on the heating chip from the Pt protective layer deposited by the gas injection system (GIS) during lamella preparation, the chip was first coated with a 20~nm carbon layer in a carbon coater (ACE600; Leica). The combined thickness of the SiN$_x$ membrane and the specimen was only several tens of nanometers, which is insufficient for conventional lamella preparation. To provide adequate thickness, the heating chip was loaded with its backside facing upward, and approximately 3~$\mu$m of Pt was deposited by GIS as a supporting layer at 30~kV and 0.1~nA. The chamber was then vented, the chip was reloaded with the front side facing upward, and an additional 3~$\mu$m Pt protective layer was deposited under the same conditions. Trench and coarse milling were performed at 30~kV with beam currents of 3 and 1~nA, respectively. After the lamella was attached to a Cu grid by lift-out, fine milling was carried out at 30~kV with 0.1 and 0.05~nA, and final polishing was performed at 10~kV with 0.02~nA.

\subsection{Mathematical Analysis: Theory}\label{sec_m_theory}

\textcolor{red}{Please be aware that this section is still in editing.}

\begin{figure}[ht]
    \centering
    \includegraphics[scale=0.5]{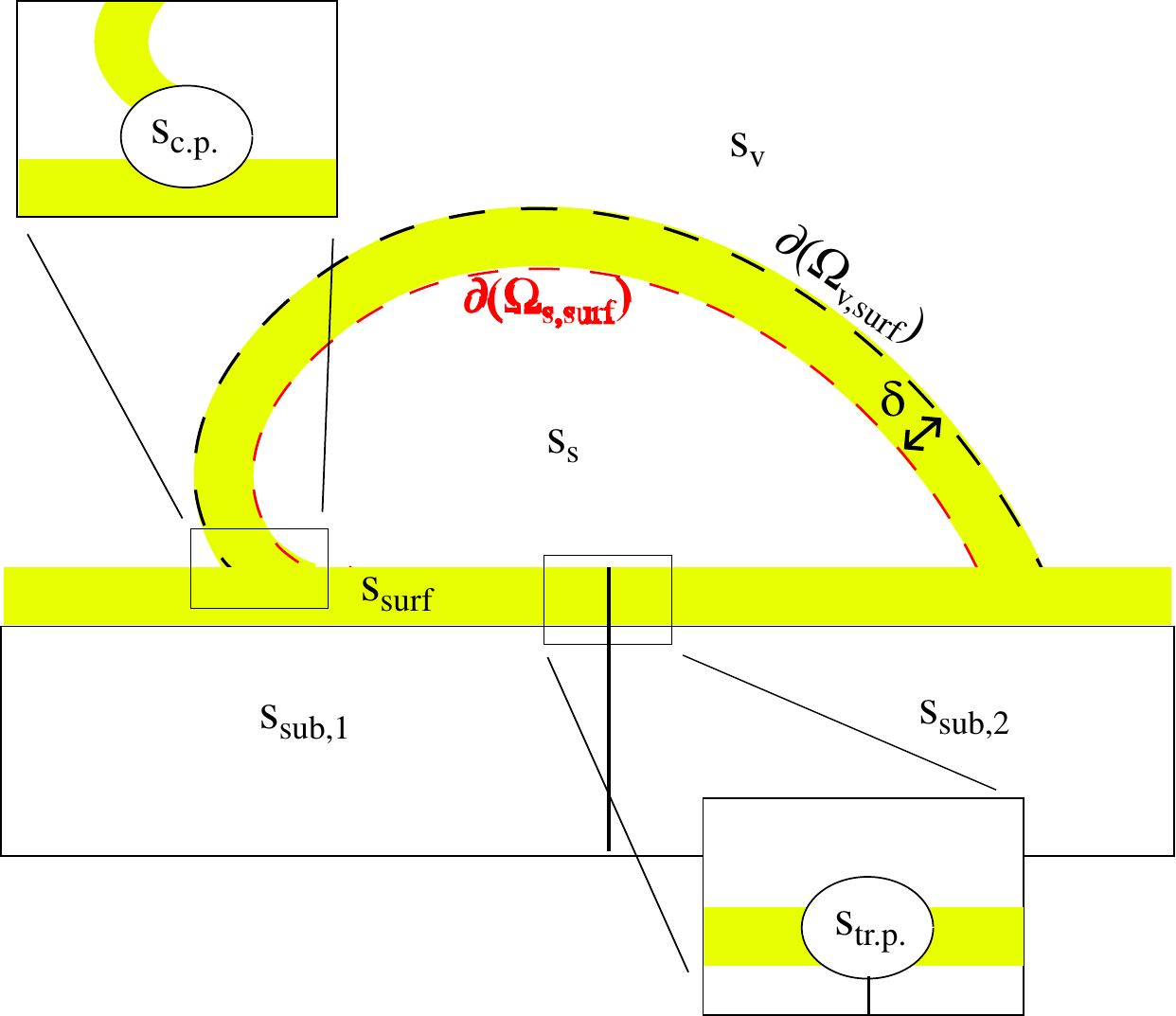}
    \caption{Schematic illustrating the decomposition of the volumes associated with a cross-section of Fig.~\ref{math_fig1} along $\hat{s}$.}
    \label{math_schem}
\end{figure}

In this section we derive Eq.~\ref{eqn_junk} using a geometry depicted in Fig.~\ref{math_fig1} and Fig.~\ref{math_schem}. Starting from the decomposition,
\begin{equation}\label{eqn_e_prod}
    0 = \pdv{S}{t} = \sum_i \pdv{}{t}\left(\int_{V_i(t)} s_i d{V_i(t)}\right),
\end{equation}
where we split the global entropy production rate into bulk vapor, near-surface, bulk solid, bulk substrate, contact point core, and triple junction core, index by $i$, for which the volume, $V = V_{v} \cup \Omega(t) \cup V_{s} \cup V_{sub} \cup V_{c.p.} \cup V_{tr.p.}$ respectively. The surface entropy density, $s_{\text{surf}}$, is not a surface excess, but a volumetric quantity defined to capture the long-range and possibly diffuse interfacial region between all phases. Each volume is a function of time to capture time to capture the translation of our cylindrical shape. Each boundary velocity can be different, since individual level sets of a diffuse interface need not evolve collectively. We define, $\delta$, as the effective interface thickness, through which $\delta s_\text{surf} = \tilde{s}_\text{surf}$, where $\tilde{s}_\text{surf}$ is a Gibbsian surface excess. $\delta$ can be a function of time, but will here be approximated as constant.

By the Reynolds transport theorem,
\begin{equation}
    \pdv{}{t}\left(\int_{\Omega(t)} s_{\text{surf}} d\Omega(t)\right) = \int_{\Omega(t)} \pdv{s_{\text{surf}}}{t} d\Omega(t) + \int_{\partial\Omega(t)} (\va{v}\cdot \vu{n})s_{\text{surf}} d(\partial\Omega(t)).
\end{equation}
and similarly for each volume. Here $\partial\Omega$ is the boundary of the surface region. Rewriting Eq.~\ref{eqn_e_prod},
\begin{equation}\label{eqn_split}
    \begin{split}
        & - \sum_i \left(\int_{\partial V_i(t)} (\va{v}_{i}\cdot \vu{n}_{i})s_{i} d(\partial V_i(t))\right) = \sum_i \left( \int_{V_i(t)} \pdv{s_{i}}{t} dV_i(t) \right)
    \end{split}
\end{equation}
the left-hand side is identified as the geometric shape change with normal $\vu{n}_i$ and velocity, $\vu{v}_i$, for each volume boundary, $i$. The right-hand side is the volumetric entropy production rate. We neglect entropy production locally in the substrate ($\partial s_{sub} / \partial t = 0$).

By neglecting the time dependence of $\delta$, we can relate integrations, {\it e.g.} as,
\begin{equation}\label{eq_int_relate}
    \int_{\partial V_{\text{s}}(t)} s_{\text{s}} \vu{n}_{\text{s}} d(\partial V_{\text{s}}(t)) = - \int_{\partial V_{\text{v}}(t)} s_{\text{s}} \vu{n}_{\text{surf}} d(\partial V_{\text{v}}(t)) = \int_{\partial\Omega_{\text{s,surf}}(t)} s_s \vu{n}_{s} d(\partial\Omega_{\text{s,surf}}(t)).
\end{equation}
The last integral is over the mutual boundary between solid and surface regions, $\partial\Omega_{\text{s,surf}}$. 

The local velocity is only non-zero along our cylindrical geometry. We pull the velocity outside of the integrals by expanding the velocity about a center of mass reference position,
\begin{equation}\label{eqn_expand}
 \va{v}(\va{r},t) = \va{v}(\va{r}_{\rm cm},t) + \big[(\va{r} - \va{r}_{cm})\cdot\nabla\big] \va{v}|_{r=r_{cm}},
\end{equation}
where $v_{cm} = v(\va{r}_{\rm cm},t)$. Higher order gradients are neglected. Keeping only the center of mass velocity contribution,
\begin{equation}\label{eqn_mp}
    \int_{\partial\Omega_{vs}(t)} (\va{v}\cdot \vu{n})s_{\text{surf}} d(\partial\Omega_{vs}(t)) = \va{v}_{\rm cm} \cdot\left(\int_{\partial\Omega_{vs}(t)} \vu{n}s_{\text{surf}} d(\partial\Omega_{vs}(t))\right) + O(\nabla\va{v}),
\end{equation}
which similarly holds for each phase boundary region. This approximation implies that our cylindrical shape translates as a rigid body. Then using Eq.~\ref{eq_int_relate},
\begin{equation}\label{eq_ahhhhhhh}
    \begin{split}
    & -\Bigg[\left(\int_{\partial\Omega(t)} (\va{v}_{\text{surf}}\cdot \vu{n}_{\text{surf}})s_{\text{surf}} d(\partial\Omega(t))\right) + \left(\int_{\partial V_s(t)} (\va{v}_{\text{s}}\cdot \vu{n}_{\text{s}})s_{\text{s}} d(\partial V_s(t))\right) + \\
    & \left(\int_{\partial V_v(t)} (\va{v}_{\text{v}}\cdot \vu{n}_{\text{v}})s_{\text{v}} d(\partial V_v(t))\right) + \left(\int_{\partial V_\text{sub}(t)} (\va{v}_{\text{sub}}\cdot \vu{n}_{\text{sub}})s_{\text{sub}} d(\partial V_\text{sub}(t))\right)\Bigg] = \\
    & \va{v}_{\rm cm} \cdot \Bigg[ \left(\int_{\partial \Omega_{v,\text{surf}}(t)} (s_\text{surf} - s_v)\vu{n_v} d(\partial \Omega_{v,\text{surf}}(t)) \right) + \left(\int_{\partial \Omega_{s,\text{surf}}(t)} (s_\text{surf} - s_s)\vu{n_s} d(\partial \Omega_{s,\text{surf}}(t)) \right) + \\
    & \sum_{i\neq j} \int_{\partial \Omega_{i,j}(t)} (s_i - s_j) \vu{n}_{ij} d(\partial \Omega_{i,j}(t)) \Bigg].
    \end{split}
\end{equation}
where the final sum is indexed over all other phase contributions (including substrate, triple junction, and contact line). For a velocity, $\va{v}_{\rm cm} = v_{\rm cm} \hat{x}$, the dot product with the substrate-solid normal gives zero. However, at singularities, such as the triple junction and contact lines, a finite dot product appears. By neglecting internal energies, $-Ts_{\text{surf}} = f_{\text{surf}}$ for a Helmholtz free density, $f$. The excess interface energy, $\gamma$, for a given boundary is determined as a function of the relative differences in entropy, $\delta$, and any triple junction or contact line core volume. In the final expression, we can identify the integrals as a configurational force ($F_{\text{config.}}$), where rigid-body motion generates entropy at a rate, $T\partial S_{\text{accretion}}/\partial t = \va{v}_{\rm cm}\cdot \va{F}_{\text{config.}}$, 

A full matched asymptotic treatment to extract the interface energies and evaluate $\va{F}_{\text{config.}}$ is outside the scope of the current work. We refer to our previous work, where variations in the exposed surface areas and constant interface energies give an estimate for $\va{F}_{\text{config.}}$.\cite{chen2025interfacial} Assuming that the shape translates rigidly,
\begin{equation}\label{eqn_mess2}
    TdS_{\text{accretion}}/dt = v_{\rm cm}l(\gamma^{v}_{NP}(\cos(\theta_{Y, +\hat{x}}) - \cos(\theta_{Y, -\hat{x}}) + G(\epsilon, \delta))
\end{equation}
per unit length $l$ along the segment.\cite{chen2025interfacial}. $\gamma^{v}_{NP}$ is the particle-interface energy, while $\theta_{Y, +\hat{x}}$ and $\theta_{Y, -\hat{x}}$ are the equilibrium contact angles of the particle on each substrate. Eq.~\ref{eqn_mess2} is a simplification of Eq.~\ref{eq_ahhhhhhh}, which accounts for solid-vapor accretion and curvature variations at the contact line and triple junction through the function $G(\epsilon, \delta)$, which can be rigorously determined through matched asymptotics of Eq.~\ref{eq_ahhhhhhh}. Additional contributions would enter Eq.~\ref{eqn_mess2} if equilibrium contact angles are not apriori assumed in the initial problem. The contact angles are functions of particle-vapor-substrate interface energies. Applying the Young-Dupr\'e relation,
\begin{equation}
    \gamma^{v}_{NP}(\cos(\theta_{Y, +\hat{x}}) - \cos(\theta_{Y, -\hat{x}})) = \Delta W^{ad},
\end{equation}
recasting the contact angles in term of the adhesion energy difference, $\Delta W^{ad}$.

The right-hand side of Eq.~\ref{eqn_split} is evaluated separately. In terms of the atomistic current, $j$, and mobility, $M$,
\begin{equation}\label{eqn_micro_entropy}
   \int_{\Omega(t)} \pdv{s_{\text{surf}}}{t} d\Omega(t) + \int_{V_v} \pdv{s_v}{t} d{V_v} + \int_{V_s} \pdv{s_s}{t} dV_{s} = \frac{l}{T} \int dA \left[ |\va{j}|^2 / M \right],
\end{equation}
where we define a cross-sectional area $A$ applying the symmetry of our cylindrical segment geometry. Space can once again be partitioned into vapor $A_{v}$, particle-vapor surface $A_{\text{surf}}$, substrate-vapor surface $A_{\text{sub-surf}}$, and particle $A_{\text{s}}$, such that $A=A_{\text{v}}\cup A_{\text{surf}}\cup A_{\text{sub-surf}} \cup A_{\text{s}}$. Mass kinetics makes no such clear distinction, as mass transport pathways exist between each domain. Furthermore, the mobility can be a complicated function of space. The mobility, $M_i$, and mass current, $j_i$, are defined for each region of space ($i\in\{v,\text{surf}, \text{sub-surf}, \text{s}\}$). For a slice along our segment geometry,
\begin{equation}\label{eqn_micro_entropy_expanded}
    \begin{split}
        \int dA \left[ |\va{j}|^2 / M \right] = \int dA_{v} \left[|\va{j}_v|^2 / M_{v}\right] + \int dA_{\text{int}} \left[ |\va{j}_{\text{int}}|^2 / M_{\text{int}} \right] + \int dA_{s} \left[|\va{j}_{s}|^2 / M_{s}\right],
    \end{split}
\end{equation}
where subscript $\text{int}$ is shorthand for all interfaces. Each current, $\va{j}_i$, needs to be determined and integrated in order to determine $v_{\rm cm}$.

We proceed to evaluate the diffusion currents associated with a geometry shown in Figure~\ref{math_fig1}. The particle surface curvature is expressed as
\begin{equation}\label{eqn_sss}
\kappa(s) = 
\begin{cases} 
    \frac{\kappa_1}{\epsilon} s & \text{for } s \in (0,\epsilon) \\
    \kappa_1 + \frac{\kappa_2 - \kappa_1}{L}(s - \epsilon) & \text{for } s \in [\epsilon, L + \epsilon] \\
    \kappa_2 - \frac{\kappa_2}{\epsilon}\left(s - \left(L+\epsilon\right)\right) & \text{for } s \in [L + \epsilon, L + 2\epsilon] 
\end{cases}
\end{equation}
in terms of arc-length, $s$, with linearly interpolated contact core region. We evaluate Eq.~\ref{eqn_micro_entropy_expanded} sequentially by contribution: We start with the surface contribution that can be solved analytically. The need for simulation is accentuated by determining the flows in the bulk solid and vapor phases, despite a quasi-stationary simplifications.

On the surface, mass is transported through adatoms driven by surface chemical potentials that include a contribution associated with surface curvature, $\kappa$. The surface current is captured through,
\begin{equation}\label{eqn_surface_chemical_potential}
    j_{\text{surf}} = - M_\text{surf}\nabla_\text{surf} \left(\mu^{o}_{\text{surf}}(\rho_{a}) + \gamma\kappa\right),
\end{equation}
where $\gamma$ is the sharp-interface equivalent surface energy, $M_\text{surf}$ is the surface mobility and $\mu^{o}_{\text{surf}}$ is the reference surface chemical potential. We identify both the adatom density gradient and particle curvature as potential driving forces for surface diffusion. The latter can be a dominant contribution at the nanoscale owing to the curvature scaling inversely with radius ($R$), $\kappa \propto 1/R$. Importantly, in our representation the adatom excess density is a physically different object from the bulk phase densities with different units.

Surface transport can be evaluated directly as,
\begin{equation}\label{eqn_surf_junk}
    \begin{split}
        \int d(A_{\text{surf}}) |\nabla_\text{surf} \kappa|^2 & = \int_{0}^{\epsilon} \left(\frac{\kappa_1}{\epsilon}\right)^2 ds + \int_\epsilon^{L + \epsilon} \left(\frac{\kappa_2 - \kappa_1}{L}\right)^2 ds + \int_{L + \epsilon}^{L + 2\epsilon} \left(\frac{\kappa_2}{\epsilon}\right)^{2} ds \\
        & = \frac{\kappa^2_1 + \kappa^2_2}{\epsilon} + \frac{(\kappa_2 - \kappa_1)^2}{L},
    \end{split}
\end{equation}
with a contribution from the corner discontinuities scaling as $1/\epsilon$. For $\kappa_i\ll1$, $\kappa_i\propto \theta_i / L$, thereby interrelating the curvature and contact angles. If $\kappa_1 = \kappa_2$, then the corner term appears to dominate. This contribution is generated from our specific curvature assumption. Eq.~\ref{eqn_sss} has discontinuities in the slope at $s = \epsilon$ and $s = \epsilon + L$. For higher order expansions in $s$ inside the core region, the O($1/\epsilon$) factor is suppressed relative to the O($1/R$) contribution. Since contact point dynamics can be stabilized with higher order curvature expansions of Eq.~\ref{eqn_surface_chemical_potential} and have also been observed to affect particle motion, we retain the regularizing core length $\epsilon$, as a first order series expansion of the core region curvature \cite{Siegel2004}.

Let $\rho$ be the vapor/solid bulk density. We assume that gradients in density, reflecting gradients in pressure and stress, are the only fields that drive transport. The current is determined as $j_{i} = - M_{i} \nabla \mu_i(\rho)$. Then since density is assumed to be the only varying field in the bulk phase, the solid and vapor chemical potentials can be expanded around a constant equilibrium $\rho_{\text{eq},i}$. This results in the simplified expression,
\begin{equation}\label{eqn_bulk_current}
    \begin{split}
        j_{i} & = - M_{i} \nabla \left( \mu_i(\rho_{\text{eq},i}) + \pdv{\mu_i}{\rho}|_{\rho = \rho_{\text{eq},i}}(\rho - \rho_{\text{eq},i})\right) \\
        & = - M_{i} \pdv{\mu_{i}}{\rho}|_{\rho = \rho_{\text{eq},i}} \nabla \rho,
    \end{split}
\end{equation}
We identify $D_{i} = M_{i} \pdv{\mu_{i}}{\rho}|_{\rho = \rho_{\text{eq},i}}$ as a classical phase-specific diffusion coefficient renormalized in the sense of time averaging such that density gradients are the only driver \cite{Burns2026}.

Eq.~\ref{eqn_bulk_current} represents a significant simplification of the underlying physics, neglecting stress-fields, cross-gradient diffusion, and non-linear diffusion, to name a few. Despite our simplification, we shall show that the resultant bulk contributions to Eq.~\ref{eqn_micro_entropy_expanded} need to be determined numerically. We must make the further assumption of being in a steady-state limit to allow some tractability. Thus, the bulk phases are assumed to reach a density configuration for which $\partial \rho / \partial t = D_{i}\nabla^{2}\rho = 0$. As a result of a curved interfacial boundary, the vapor and solid density near the interface are constrained through the Gibbs--Thomson relation,
\begin{equation}\label{eqn_GT_general}
    \left( \rho_s - \eta \rho_v \right) = \left( \rho^o_s - \eta \rho^o_v \right) + \frac{\gamma^{v}_{Pt} \kappa \Omega}{d\mu_{s}/d\rho|_{\rho = \rho^o_s}}.
\end{equation}
Here $\Omega$ is the atomic volume, while the coefficient $\eta = \Big(d\mu_{v}/d\rho|_{\rho = \rho^o_v}\Big/d\mu_{s}/d\rho|_{\rho = \rho^o_s}\Big)$ interrelates the solid and vapor equilibrium compressibilities. When either $\eta\rightarrow0$ or $\eta^{-1}\rightarrow0$, one recovers the classic Gibbs--Thomson result, in which one phase is incompressible. Eq.~\ref{eqn_GT_general} is lowest order Gibbs--Thomson relation in terms of curvature and may in general have curvature dependent interface energies that modify density profiles near the contact points.

To decouple the density of each phase, we invoke equality of the grand potential ($\Omega_{i} = f_i - \mu_i\rho$) across the interface, perturbing around the equilibrium phase densities,
\begin{equation}\label{eqn_equal_grand_potential}
    \begin{split}
        \rho_{s} \Big( \mu_{\text{eq}} + \pdv{\mu_{s}}{\rho}|_{\rho = \rho^o_s}\rho_s^o \Big) & = \rho_{v} \Big( \mu_{\text{eq}} + \pdv{\mu_{v}}{\rho}|_{\rho = \rho^o_v}\rho_v^o \Big) + \Big( f_v(\rho_v^o) - f_{s}(\rho_s^o)\Big) \\
        & - \Big[\mu_{\text{eq}}\rho_v^o - \mu_{\text{eq}} \rho_s^o\Big].
    \end{split}
\end{equation}
Using Eq.~\ref{eqn_GT_general} together with Eq.~\ref{eqn_equal_grand_potential}, the near-boundary density is uniquely determined as $\rho_{i} = \Gamma_0^i + \Gamma^i_1 \kappa$. The near-surface boundary density is a function of the boundary curvature, with $\Gamma_j^i$ a function of flat equilibrium thermodynamic variables. The geometry of Fig.~\ref{math_fig1}, then implies,
\begin{equation}\label{eqn_density_along_surface}
    \begin{split}
    \rho_{i}(s) & = (\Gamma_0^i + \Gamma^i_1 \kappa_1) + \Gamma_1^i\frac{(\kappa_2 - \kappa_1)}{L}s \\
    & = \rho^i_0 + \rho^i_1 s,
    \end{split}
\end{equation}
in terms of arclength, $s$.

To evaluate the entropy production rate, we note our assumption $\nabla^{2}\rho = 0$ implies that $|\nabla\rho|^2 = \nabla \cdot (\rho\nabla\rho)$. Thus,
\begin{equation}\label{eqn_simplification_step_1}
\begin{split}
    I_{\text{bulk},i} = \int dA_{i} \Big[ |j_{i}|^2 / M_i\Big] & = \int dA_{i} \Big[ \frac{(M_{i}\pdv{\mu_{i}}{\rho}|_{\rho = \rho_{\text{eq},i}})^2}{M_{i}} |\nabla \rho|^2\Big] \\
    & = \left(\pdv{\mu_{i}}{\rho}|_{\rho = \rho_{\text{eq},i}}\right)^2 M_{i}\int \Big[ \rho \nabla\rho\Big] \cdot d(\partial A_{i}),
    \end{split}
\end{equation}
in which the last expression is an integral over the boundary of our domain, $\partial A_i$, including edges. If along the substrate boundary we assume $\nabla \rho \cdot n = 0$, then Eq.~\ref{eqn_simplification_step_1} reduces to an integral along the nanoparticle surface. The integral comprises of contributions near the contact point and along the particle. We shall focus on the latter for illustration. By expanding $q=\nabla \rho \cdot n$ in a Legendre basis,
\begin{equation}
    q(s) = \sum_{n=0}^\infty q_n P_n(s),
\end{equation}
which resonates with 
\begin{equation}
    \rho(s) = \rho^i_0 P_0(s) + \rho^i_1 P_1 (s)
\end{equation}
in the integral. Using the orthogonality of $P_i$,
\begin{equation}
    \int_0^L \rho (\nabla\rho \cdot n) ds = \frac{L}{2} \left( 2\rho^i_0 q_0 + \frac{2}{3}\rho_1^i q_1\right).
\end{equation}

The coefficients $q_i$ are determined from solving for the bulk density profile. Given our geometry,
\begin{equation}\label{eqn_bulk_densities}
    \rho(\va{r}) = \rho^i_o + \int \Big[\rho(\va{r}') (\nabla^{'}G(\va{r}, \va{r}')\cdot n) - G(\va{r}, \va{r}') q(\va{r})\Big] d(\partial A_i'), 
\end{equation}
using the Green's function, 
\begin{equation}
G(r,r') = \frac{1}{2\pi}\Big(\log\big(\sqrt{(x-x')^2 + (y-y')^2}\big) + \log\big(\sqrt{(x-x')^2 + (y+y')^2}\big)\Big),
\end{equation}
which satisfies, $\nabla^2 G(\va{r}, \va{r'}) = \delta(\va{r}-\va{r}')$ and our boundary conditions. 
Restricting Eq.~\ref{eqn_bulk_densities} to the surface results in,
\begin{equation}\label{eqn_thingy}
\int_0^L q(s') G(s,s') ds' = \int_0^L \rho(s') (\nabla G \cdot n)  ds' - \big(\rho(s) - \rho^i_o \big).
\end{equation}
In the Legendre basis, this integral expression is reduced by orthogonality and recast as,
\begin{equation}\label{eqn_matrix}
    \sum_{n=0}^\infty q_n P_n (s) \sum_{m=0}^\infty c_{n,m} = \sum_{n=0}^\infty b_n P_{n}(s)
\end{equation}
for some $c_{n,m}$ and $b_n$ determined from expanding Eq.~\ref{eqn_thingy}
To determine $q = \nabla \rho \cdot n$ along the particle surface requires solving for the bulk density profiles.

We can see that despite numerous simplifications, the entropy production rates, $I_{\text{bulk},i}$, require numeric determination. Consequently, we turn to phase field simulation for their direct capture. Nonetheless, by combining Eqs.~\ref{eqn_surf_junk}, and Eqs~\ref{eqn_simplification_step_1} determined via Eq.~\ref{eqn_matrix} gives a closed-form expression for the center-of-mass velocity. In the small-angle approximation, the local particle curvature, $\kappa_i \approx \theta_i / L$, reduces the center-of-mass velocity to a function primarily in terms of particle size and contact angle difference.

\subsection{Phase-Field Model: Simulation}\label{sec_PF_sim}

A binary extension of a previous phase-field model for adsorption is used to simulate the nanoparticle migration mechanism.\cite{Burns2026} We identify the relevant variables with which to construct an energy landscape. Only then can the motion be examined following energy minimization in time.

We isolate the nanoparticle species (Pt) and substrate species as the main contributors to the dynamics. A thermally averaged atomic number density field, $\rho_{i}$, is assigned to each species $i\in\{\phi, \psi\}$. Our experimental target system involves multiple phases and interfacial overlaps. We can separately track the phase transformations through field identifiers, $\phi$ and $\psi$, for the platinum and substrate, respectively. Each identifier field tracks the effective local potential landscape, with a value of $1$ assigned to a solid configuration and $0$ for the homogeneous vapor phase. Values between these extrema denote the interface. We thus account for four different bulk phases: $(\phi=0, \psi=0)$, $(\phi=1, \psi=0)$, $(\phi=0, \psi=1)$, and $(\phi=1, \psi=1)$. The first captures a mixed vapor of platinum and substrate species. The second corresponds to the nanoparticle, a homogeneous distribution of substrate species with platinum occupying lattice sites. The third represents the opposite of the second, while the final phase describes a scenario where both platinum and substrate species occupy lattice sites mutually. An ABAB binary alloy would be an example final configuration, which is included here for completeness despite not being represented in our experiments.

With the relevant field variables in hand, we construct the energy landscape as a perturbative expansion in gradients and non-linear couplings to capture both bulk thermodynamics and an approximate interface energy. Starting from a flat surface, the free energy, $F$, can be expanded as,
\begin{equation}\label{eqn_free_energy}
    F[\rho_{\psi}, \rho_\phi, \psi, \phi] = \int dV \Big[f_{\text{bulk}} + f_{\text{barrier}} + f_{\text{gradient}} \Big]
\end{equation}
with an account of the bulk phase free energies, $f_{\text{bulk}}$, a term approximating the transformation barriers, $f_{\text{barrier}}$, and a gradient energy contribution, $f_{\text{gradient}}$.

The bulk free energy density is decomposed as a sum over the four phases identified previously,
\begin{equation}\label{eqn_wow}
    f_{\text{bulk}} = \sum_{i,j \in \{s,v\}} A_{ij}(\phi, \psi)f_{ij}(\rho_\phi, \rho_{\psi}).
\end{equation}
$f_{ij}$ is the phase-specific bulk free energy density expressed by a multivariable quadratic series expansion in both $\rho_{\phi}$ and $\rho_{\psi}$. Thus,
\begin{equation}
    f_{ij} = f_i(\rho_\phi) + f_j(\rho_\psi) + \sum_{n,m \in \{1,2\}} \alpha^{i,j}_{n,m}\rho^n_\psi\rho^m_\phi.
\end{equation}
and the pure-phase free energy,
\begin{equation}
    f_i(\rho) = \alpha_{i,0} + \alpha_{i,1}(\rho-\rho_{\text{eq}}) + \alpha_{i,2}(\rho - \rho_{\text{eq}})^2.
\end{equation}
The coefficients, $\alpha_{i,j}$, are constants. Meanwhile, $A_{ij}$ in Eq.~\ref{eqn_wow} are interpolation functions taken as,
\begin{equation}
    \begin{split}
    A_{ss}(\phi, \psi) = \frac{1}{4}\Bigg(1 + \tanh\Big(\frac{\phi - \phi_{s,o}}{s_1}\Big)\Bigg)\Bigg(1 + \tanh\Big(\frac{\psi - \psi_{s,o}}{s_2}\Big)\Bigg), \\
    A_{sv}(\phi, \psi) = \frac{1}{4}\Bigg(1 + \tanh\Big(\frac{\phi - \phi_{s,o}}{s_1}\Big)\Bigg)\Bigg(1 - \tanh\Big(\frac{\psi - \psi_{v,o}}{s_2}\Big)\Bigg), \\
    A_{vs}(\phi, \psi) = \frac{1}{4}\Bigg(1 - \tanh\Big(\frac{\phi - \phi_{v,o}}{s_1}\Big)\Bigg)\Bigg(1 + \tanh\Big(\frac{\psi - \psi_{s,o}}{s_2}\Big)\Bigg), \\
    A_{vv}(\phi, \psi) = \frac{1}{4}\Bigg(1 - \tanh\Big(\frac{\phi - \phi_{v,o}}{s_1}\Big)\Bigg)\Bigg(1 - \tanh\Big(\frac{\psi - \psi_{v,o}}{s_2}\Big)\Bigg).
    \end{split}
\end{equation}
splitting the spatial domain via a Haar-type basis transform with regularization scales, $s_1$ and $s_2$. The sets $\phi\in\{\phi_{o,v}, \phi_{o,s}\}$ and $\psi\in\{\psi_{o,v}, \psi_{o,s}\}$ map out interfacial regions. In these regions, a barrier energy can be constructed. For the vector $\mathbf{a} = (A_{ss}, A_{sv}, A_{vs}, A_{vv})$,
\begin{equation}
    f_\text{barrier} = H_\phi(\psi)\phi^2(1-\phi^2) + H_\psi(\phi)\psi^2 (1-\psi)^2 + G\psi^2\phi^2 + \sum_{i\neq j}\Big( \mathbf{a}_{i}\mathbf{a}_{j} f^{ij}_{\text{int}}(\rho_\phi, \rho_\psi) \Big),
\end{equation}
which introduces $H_\phi(\psi) = a_{\phi,0} + a_{\phi,2}\psi^2$, controlling the $\phi$ interface width, $H_\psi(\phi) = a_{\psi,0} + a_{\psi,2}\phi^2$, controlling the $\psi$ interface width, and $G\psi^2\phi^2$ that supplies a repulsive interaction between the fields. Lastly, a sum over interfacial regions includes possible long-range interactions that affect the local thermodynamics.

A gradient energy is then included to stabilize finite-width transformation interfaces,
\begin{equation}
    f_\text{gradient} = \frac{1}{2}\sum_{\{\xi_1, \xi_2\}\in\{\rho_\psi, \rho_\phi, \psi, \phi\}} \Big(\epsilon_{\xi_1, \xi_2}\nabla\xi_1 \cdot\nabla\xi_2 + \mathbf{A_{\xi_1, \xi_2}}\cdot\big( \nabla\xi_1 \cross \nabla\xi_2\big)\Big),
\end{equation}
where the sum is taken without double-counting. The additional dot and cross products between fields capture how surfaces can be penalized when in contact and reorient. $\mathbf{A_{\xi_1, \xi_2}}$ is here a vector consisting of higher-order gradient cross-couplings between fields. As later shown, a constant $\mathbf{A_{\xi_1, \xi_2}}$ has no impact on the dynamics. The coefficient $\epsilon_{\psi,\phi}$ is used as the numeric parameter controlling the surface adhesion energy.

The system evolves along our free energy landscape via,

\begin{equation}\label{eqn_time_derivatives}
    \begin{split}
        \pdv{\rho_i}{t} & = \nabla\cdot\left(\nabla(\fdv{F}{\rho_i})\right), \\
        \pdv{\phi}{t} & = -\fdv{F}{\phi}, \\
        \pdv{\psi}{t} & = -\fdv{F}{\psi},
    \end{split}
\end{equation}
where
\begin{equation}\label{eqn_variational_derivatives}
    \begin{split}
        \fdv{F}{\rho_i} = \pdv{f_\text{bulk}}{\rho_i} + \pdv{f_\text{barrier}}{\rho_i} - \frac{1}{2}\sum_{\xi_1\in\{\rho_\psi, \rho_\phi, \psi, \phi\}}2^{\delta_{\xi_1, \rho_i}}\Big(\epsilon_{\xi_1, \rho_i}\nabla^2 \xi_1 - \nabla\xi_1 \cdot\big(\nabla \cross A_{\xi_1, \rho_i}\big)\Big),\\
        \fdv{F}{\phi} = \pdv{f_\text{bulk}}{\phi} + \pdv{f_\text{barrier}}{\phi} - \frac{1}{2}\sum_{\xi_1\in\{\rho_\psi, \rho_\phi, \psi, \phi\}}2^{\delta_{\xi_1, \phi}}\Big(\epsilon_{\xi_1, \phi}\nabla^2 \xi_1 - \nabla\xi_1 \cdot\big(\nabla \cross A_{\xi_1, \phi} \big)\Big), \\
        \fdv{F}{\psi} = \pdv{f_\text{bulk}}{\psi} + \pdv{f_\text{barrier}}{\psi} - \frac{1}{2}\sum_{\xi_1\in\{\rho_\psi, \rho_\phi, \psi, \phi\}}2^{\delta_{\xi_1, \psi}}\Big(\epsilon_{\xi_1, \psi}\nabla^2 \xi_1 - \nabla\xi_1 \cdot\big(\nabla \cross A_{\xi_1, \psi}\big)\Big),
    \end{split}
\end{equation}
and $\delta_{\xi_1, \psi}$ is a Kroenecker delta. The specific form of dynamic equation follows from dynamic density functional theory as described in Ref.~\citenum{Burns2026}.

To keep the model representative of the experiments, the substrate is treated as non-evolving. Hence, $\partial \phi / \partial t = 0$ and $\partial \psi/\partial t = 0$. We set $\psi=\rho_\psi$ to further simplify the coefficient set.

Simulations are carried out using a finite-volume discretization with Krylov time stepping in SUNDIALS.\cite{Hindmarsh2005,Gardner2022} All numeric parameters are tabulated in the Supporting Information.

\section{Associated Content}

\subsection{Supporting Information}

Cross-sectional HRTEM, fast Fourier transform, and EDS characterization of the transformed support; time-resolved \textit{in situ} SAED documenting the phase evolution of the support; Pt particle size distributions before heating and before the passage of the secondary front; measurement of the secondary front velocity; schematic of the cross-sectional lamella preparation; and phase-field simulations of finite front width and mobility variations, with the full set of numerical and free-energy parameters (PDF). Movie S1: \textit{in situ} bright-field TEM image sequence of the region in Figure~\ref{fig1} from 800 to 2500~s at 800~$^{\circ}$C, showing the passage of the secondary front through the supported Pt nanoparticles (MP4).

\section{Acknowledgments}

This study was supported by the National Science Foundation, Division of Materials Research, Metals and Metallic Nanostructures program, under grant DMR-2303084. This work was performed in part at the University of Pennsylvania's Singh Center for Nanotechnology, an NSF National Nanotechnology Coordinated Infrastructure (NNCI) member supported under grant NNCI-2025608, and through the use of facilities supported by the University of Pennsylvania Materials Research Science and Engineering Center (MRSEC) under grant DMR-2309043. We thank Lucy Decker, Shengsong Yang, and Christopher Murray of the University of Pennsylvania Department of Chemistry for assistance with nanoparticle synthesis and self-assembly.

% Any people that helped -> Mention the Al_2O_3 manufacturers, be clear what they did.
% Grants

\newpage
\bibliography{ref_20261017.bib}

\end{document}

\maketitle

\renewcommand\thefigure{S\arabic{figure}}
\renewcommand\figurename{Figure}
\newcounter{sifig} % create an extra counter variable

\renewcommand\thetable{S\arabic{table}}
\renewcommand\tablename{Table}
\newcounter{sitab} % create an extra counter variable

\begin{figure}[ht]
    \centering
    \includegraphics[width=\textwidth]{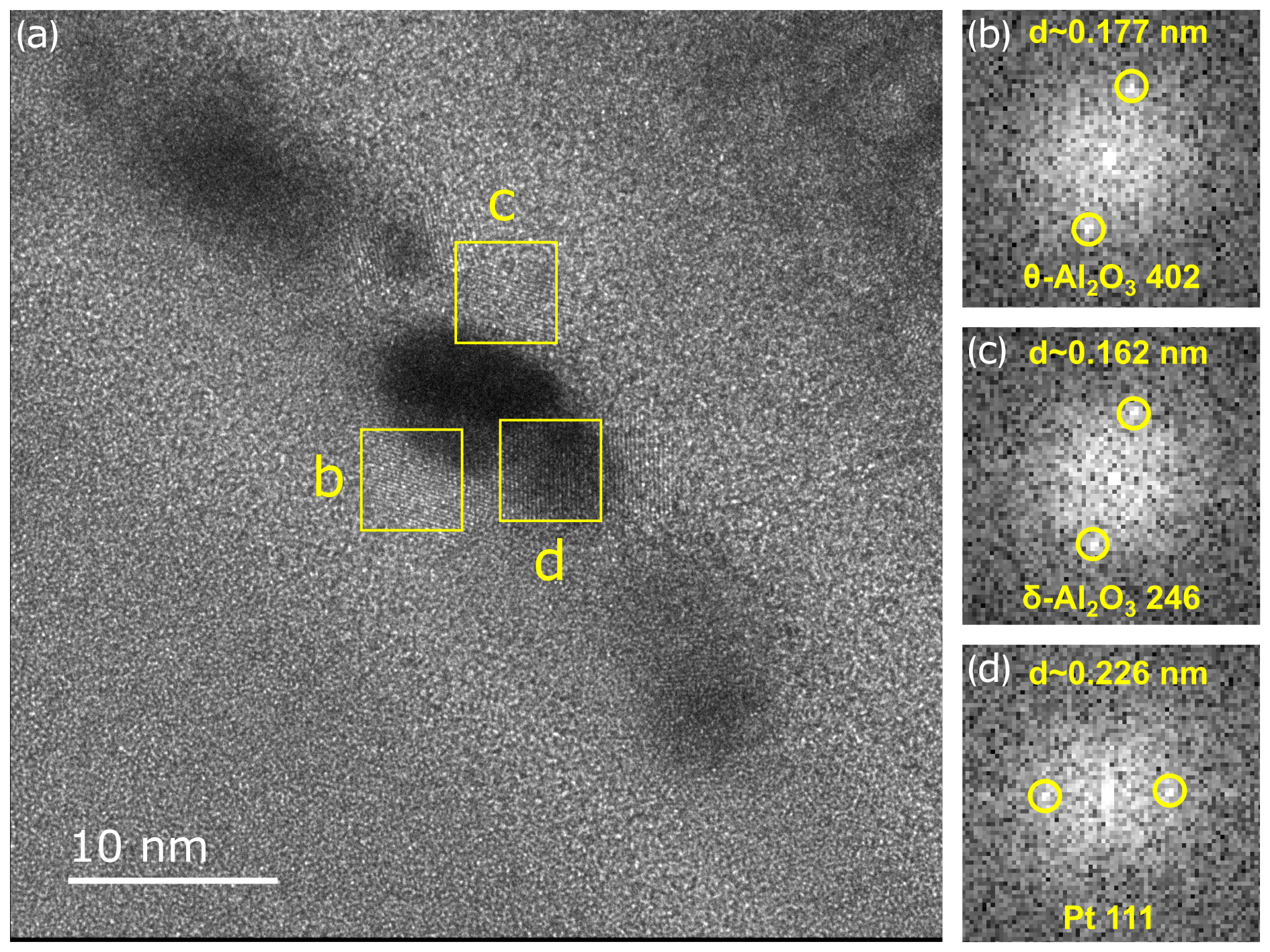}
     \caption{Cross-sectional HRTEM of the transformed support and a sintered Pt particle. The lamella was prepared by focused ion beam milling from a 10~nm AlO$_x$ film carrying Pt nanoparticles that had been subjected to the same \textit{in situ} heating history at 800\,$^{\circ}$C. (a) HRTEM image of a Pt particle embedded in the crystallized alumina. Because the alumina layer is tilted relative to the electron beam rather than viewed edge-on, crystalline alumina is projected both above and below the particle; the boxed regions b, c, and d mark the areas analyzed in (b)--(d). (b, c) Fast Fourier transforms of the alumina regions, with spacings consistent with $\theta$-Al$_2$O$_3$ 402 ($d \approx 0.177$~nm, b) and $\delta$-Al$_2$O$_3$ 246 ($d \approx 0.162$~nm, c); the latter coincides within the measurement uncertainty with $\gamma$-Al$_2$O$_3$ 422 and $\theta$-Al$_2$O$_3$ 511 and 203. (d) Fast Fourier transform of the particle, indexing to face-centered-cubic Pt ($d \approx 0.226$~nm, 111).}
\end{figure}
\newpage

\begin{figure}[ht]
    \centering
    \includegraphics[width=\textwidth]{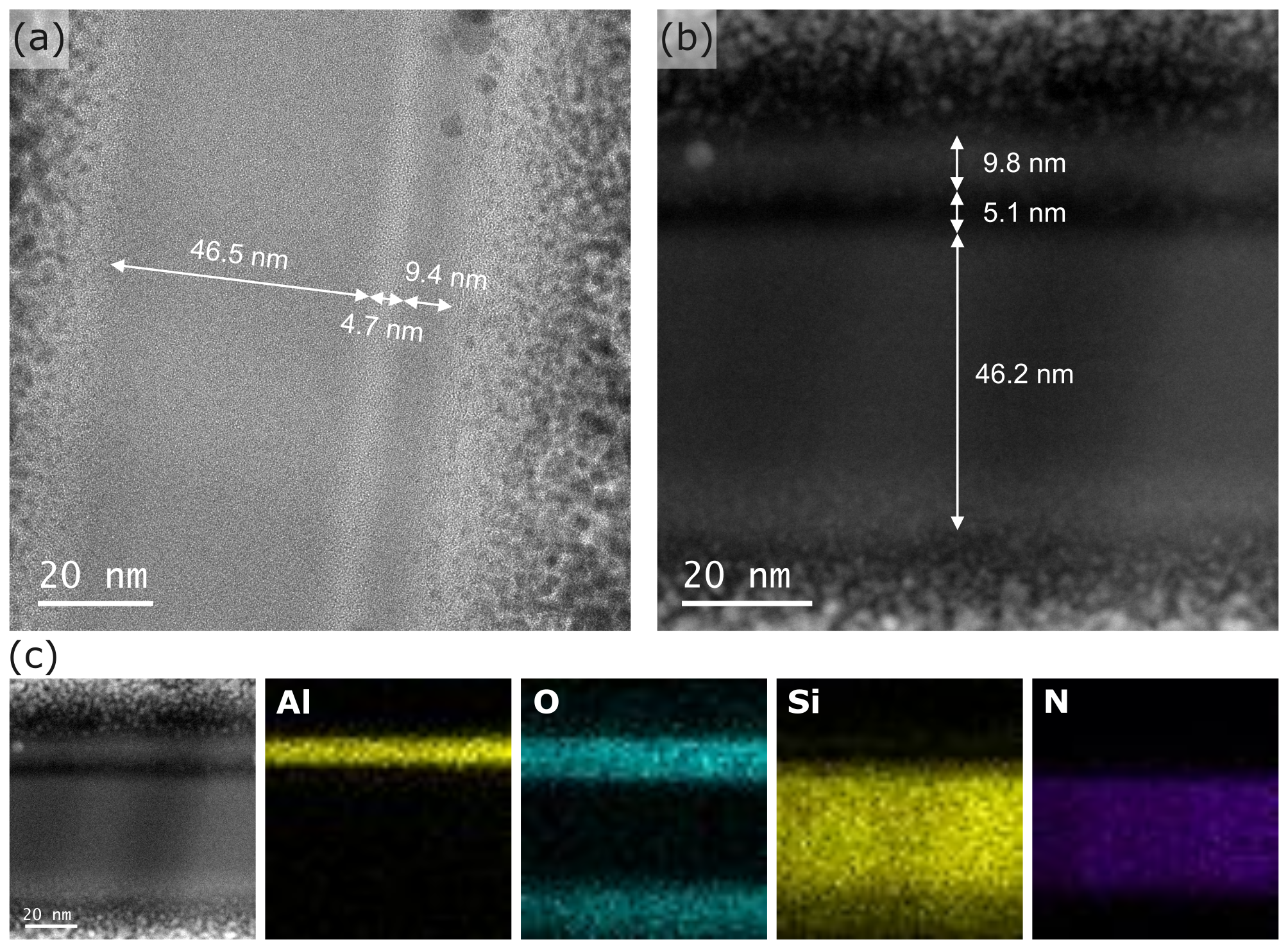}
    \caption{Cross-sectional thickness and layer structure of the same lamella. (a) Bright-field TEM image of the film stack; the alumina layer ($\sim$9.4~nm) sits on a thin silicon oxynitride interlayer ($\sim$4.7~nm), the oxidized surface of the SiN$_x$ membrane ($\sim$46.5~nm). (b) HAADF-STEM image of the same region, giving corresponding thicknesses of $\sim$9.8~nm (alumina), $\sim$5.1~nm (silicon oxynitride), and $\sim$46.2~nm (SiN$_x$). (c) STEM image and EDS maps of Al, O, Si, and N. The maps resolve the alumina layer (Al, O), the SiN$_x$ membrane (Si, N), and the intervening O-enriched silicon oxynitride (SiN$_x$O$_y$) layer, consistent with the alumina/SiN$_x$O$_y$/SiN$_x$ stack. The alumina remains continuous at approximately its as-deposited thickness, with no localized thickening and no detachment from the substrate.}
\end{figure}
\newpage

% \begin{figure}[ht]
%     \centering
%     \includegraphics[width=\textwidth]{SI/sifig3.png}
%      \caption{Time-resolved \textit{in situ} SAED during heating of a 20~nm AlO$_x$ film carrying Pt nanoparticles held at 800\,$^{\circ}$C for 100~min. (a) Radially integrated intensity profiles versus scattering vector $1/d$ at room temperature and at 0--100~min in 5~min steps; reference stick patterns for $\alpha$-, $\theta$-, and $\gamma$-Al$_2$O$_3$ (top) and Pt (bottom) are shown for indexing, and the vertical line marks the $\alpha$-Al$_2$O$_3$ 024 reflection whose integrated intensity is plotted in Figure~2(B). (b, c) Representative SAED patterns recorded before and after the heating process, showing the change from diffuse rings to discrete crystalline reflections.}
% \end{figure}
% \newpage

\begin{figure}[ht]
    \centering
    \includegraphics[width=\textwidth]{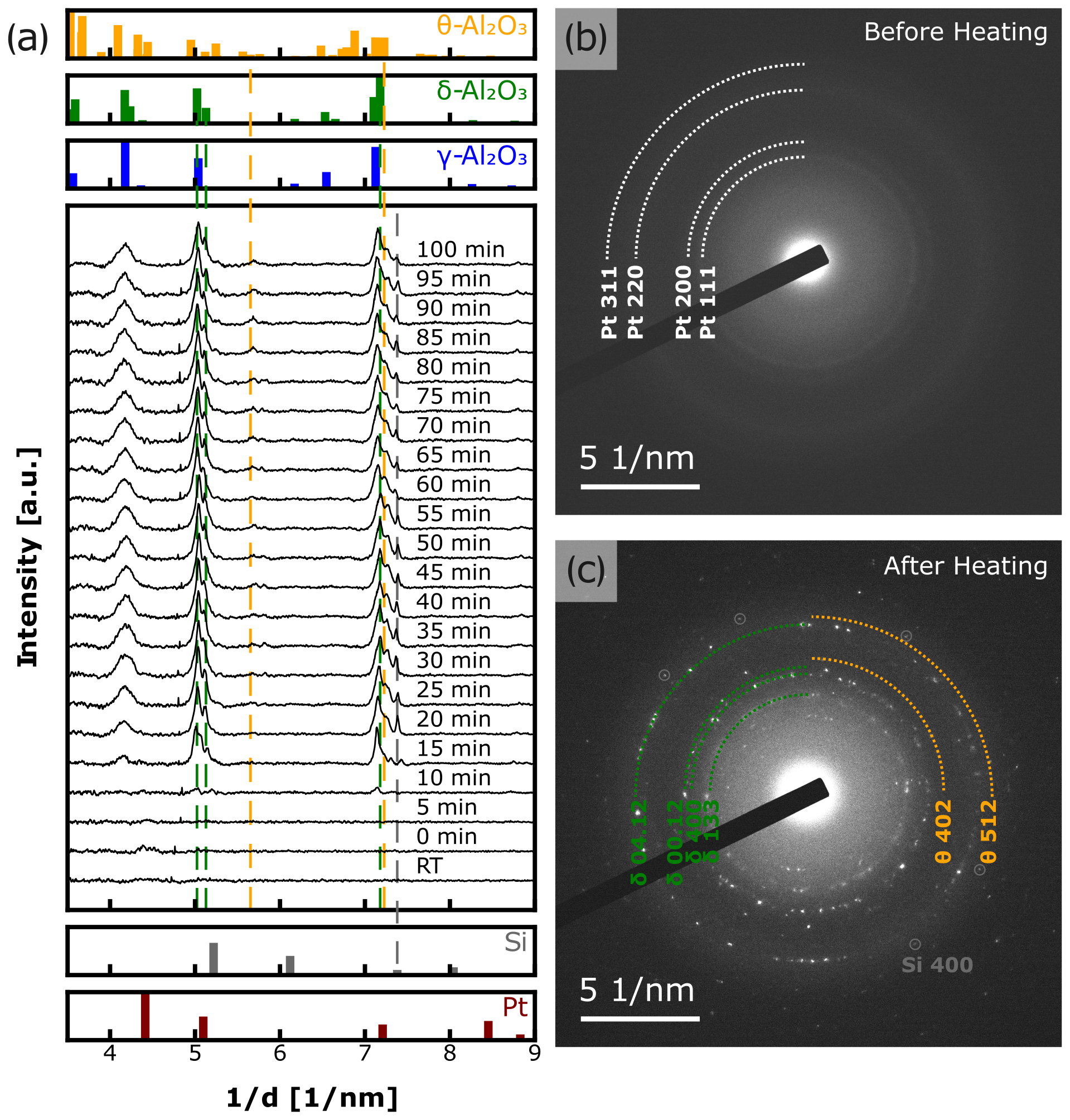}
     \caption{Time-resolved \textit{in situ} SAED during heating of a 20~nm AlO$_x$ film carrying Pt nanoparticles held at 800\,$^{\circ}$C for 100~min. (a) Radially integrated intensity profiles versus scattering vector $1/d$ at room temperature and at 0--100~min in 5~min steps; reference stick patterns for $\theta$-, $\delta$-, and $\gamma$-Al$_2$O$_3$ (top) and Si and Pt (bottom) are shown for indexing. Dashed lines mark the $\delta$-Al$_2$O$_3$ 400, 0,0,12, and 0,4,12 reflections (green), the $\theta$-Al$_2$O$_3$ 402 and 512 reflections (orange), and the Si 400 reflection (gray); the intensity of the $\delta$-Al$_2$O$_3$ 0,0,12 shoulder is plotted in Figure~2(B). (b, c) Representative SAED patterns recorded before and after the heating process, showing the change from diffuse rings to discrete crystalline reflections; rings and reflections are indexed as labeled.}
\end{figure}
\newpage

\begin{figure}[ht]
    \centering
    \includegraphics[width=0.5\textwidth]{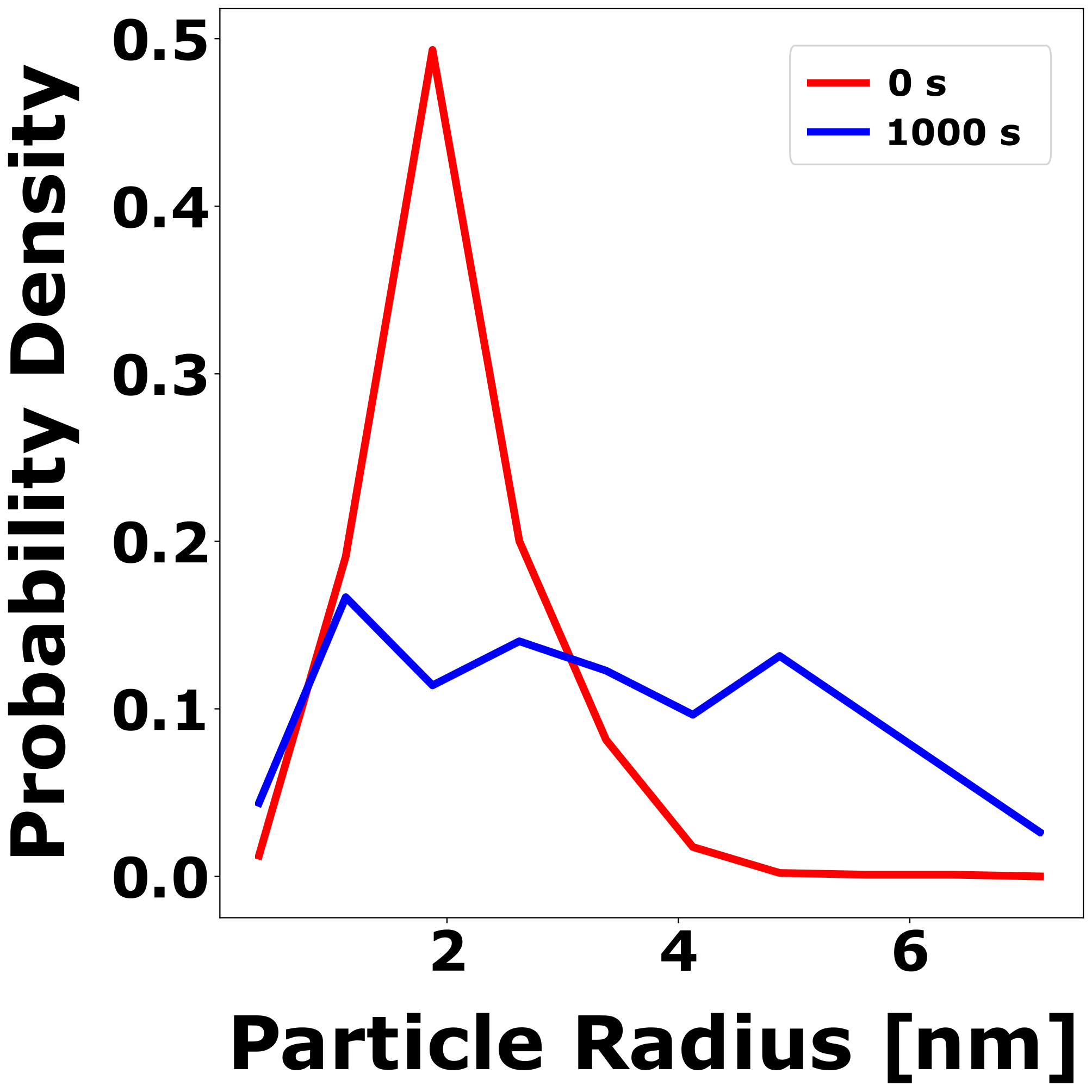}
    \caption{Pt particle size distributions before heating (0~s, red) and before the passage of the secondary front (1000~s, blue), the latter chosen to precede the onset of the darker contrast at $\sim$1180~s ($\sim$19~min) in Figure~2. The distribution broadens toward larger radii as expected from coalescence during the first transformation, while a substantial population of small particles persists, comparable in size to those that migrated readily during the first transformation.}
\end{figure}
\newpage

\begin{figure}[ht]
    \centering
    \includegraphics[width=\textwidth]{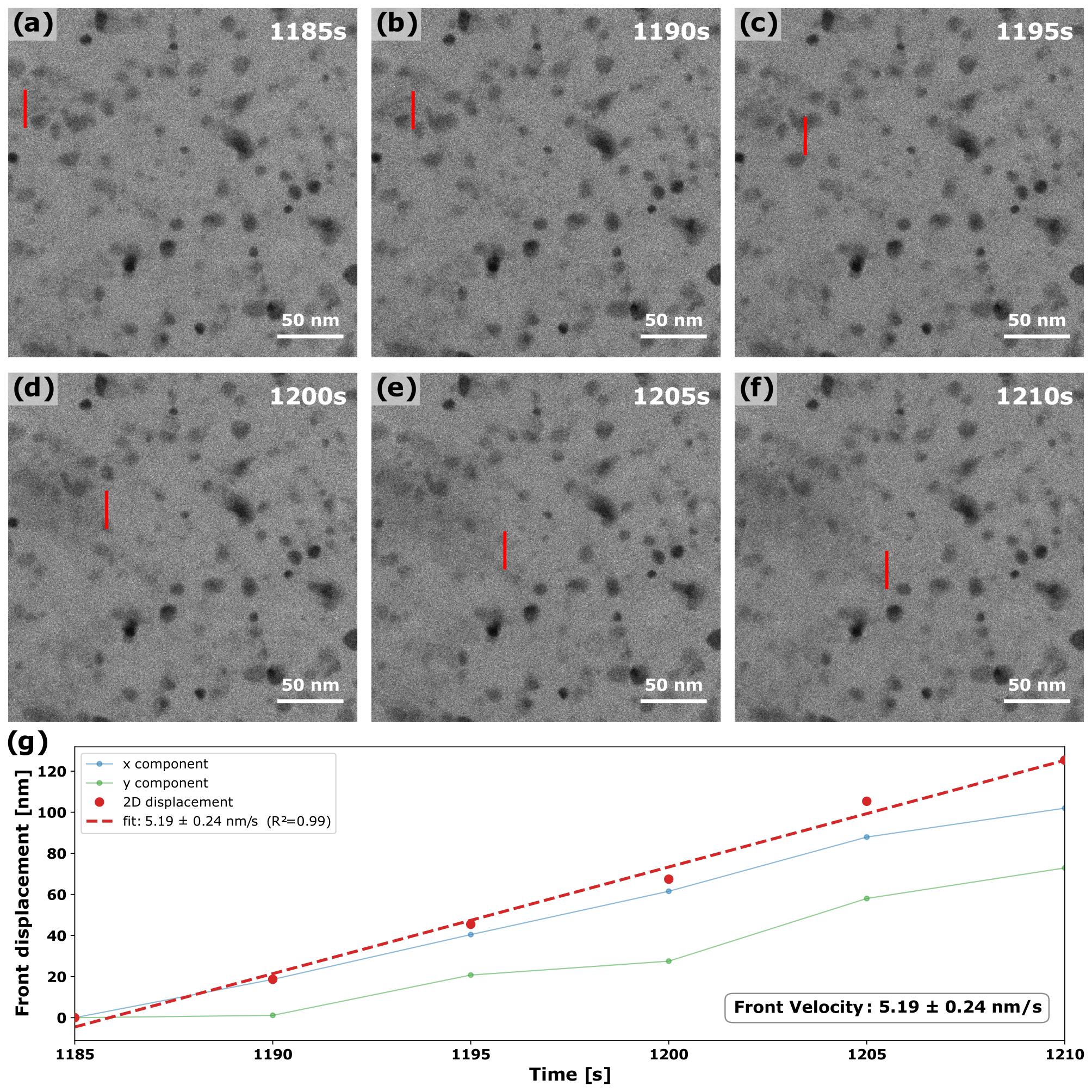}
    \caption{Secondary front velocity measurement from the \textit{in situ} experiment of Figure~1. (a--f) Bright-field images at 1185, 1190, 1195, 1200, 1205, and 1210~s; the red segment marks the leading edge of the secondary front in each frame as it advances across the field of view. (g) Displacement of the front along the $x$ and $y$ directions and the resulting two-dimensional displacement versus time; a linear fit (dashed line, $R^2 = 0.99$) gives a front velocity of $5.19 \pm 0.24$~nm\,s$^{-1}$.}
\end{figure}
\newpage

\begin{figure}[ht]
    \centering
    \includegraphics[width=\textwidth]{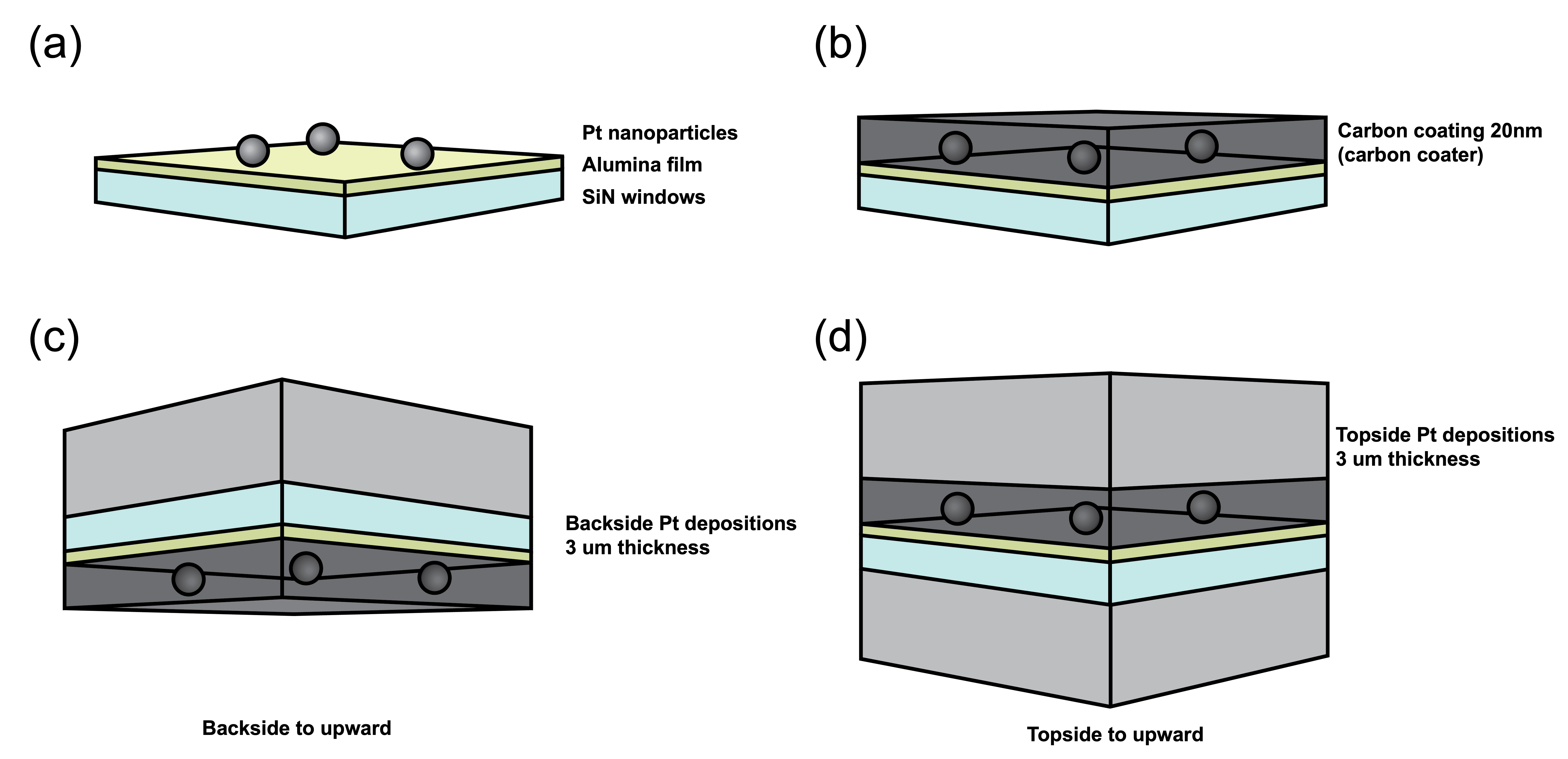}
    \caption{Schematic of the cross-sectional lamella preparation. (a) Starting configuration: Pt nanoparticles on the alumina film supported by the SiN$_x$ membrane window of the heating chip, after the \textit{in situ} heating experiment. (b) A 20~nm carbon layer is deposited over the particles in a carbon coater, marking the original specimen surface so that the Pt nanoparticles can be distinguished from the Pt deposited later by the gas injection system. (c) The chip is loaded with the backside facing upward and approximately 3~$\mu$m of Pt is deposited as a supporting layer. (d) The chip is reloaded with the front side facing upward and a further 3~$\mu$m Pt protective layer is deposited, after which trench milling, lift-out, and thinning proceed. Drawings are not to scale.}
\end{figure}
\clearpage

\vspace*{\fill}
\begin{figure}[H]
    \centering
    \includegraphics[width=\textwidth]{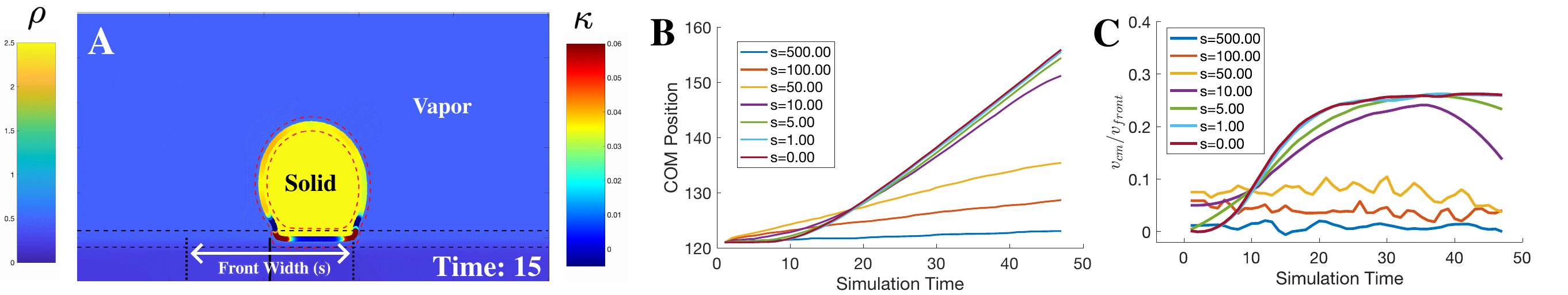}
    \caption{(A) Simulation domain configuration with finite size crystallization front. Adhesion energy is assumed to obey $\Delta W = \frac{(W_1 + W_2)}{2} + \frac{(W_1 - W_2)}{2}\tanh(\frac{x-x_{\text{front}}}{s})$. (B) Time dependent center of mass position (COM) and (C) time dependent relative center of mass to front velocity for varying front widths, $s$.}
    \label{math_fig5}
\end{figure}

\begin{figure}[H]
    \centering
    \includegraphics[width=\textwidth]{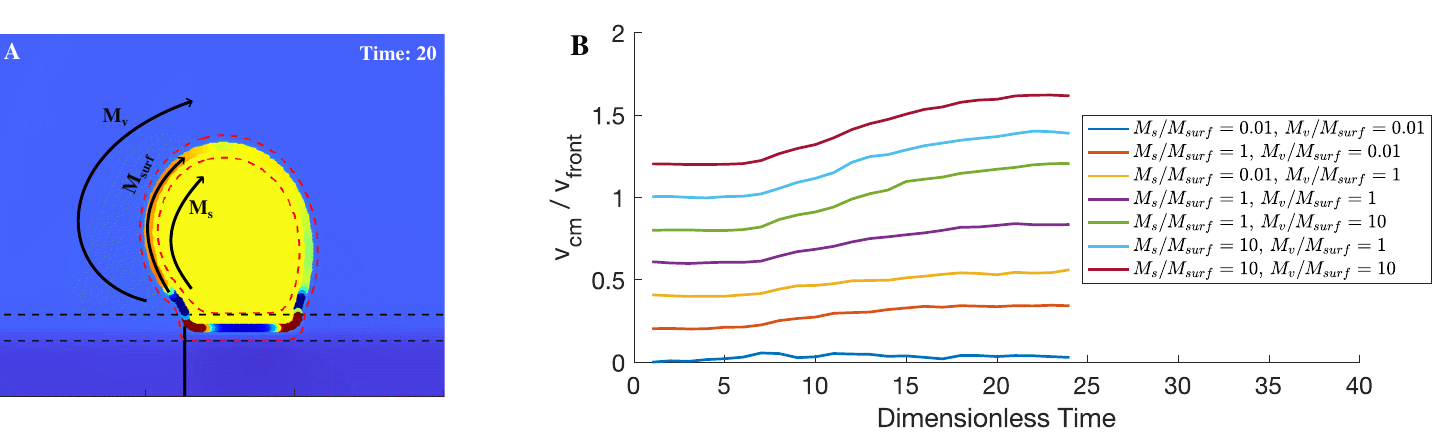}
    \caption{(A) Simulation domain with three different diffusion pathways, $M_v$ (vapor), $M_{\text{surf}}$ (surface), $M_{s}$ (solid). (B) Waterfall plot, shifted vertically by $0.2$, of center of mass velocity for different magnitude mobility coefficients.}
    \label{math_fig6}
\end{figure}
\vspace*{\fill}
\clearpage

\vspace*{\fill}
\begin{table}[H]
\centering
\begin{tabular}{||p{2cm}|p{2cm}|p{2cm}|p{2cm}|p{2cm}|p{2cm}||}
 \hline\hline
 $\Delta_x$ & $\Delta_y$ & dx & dy & dt & $\text{r}_{\text{tol}}$ \\ [0.5ex] 
 \hline
 160 & 100 & 0.8 & 0.8 & $5\cdot10^{-4}$ & $10^{-5}$ \\ [1ex] 
 \hline\hline
\end{tabular}
\caption{List of numeric parameters used.}
% \label{tab:numeric}\refstepcounter{sitab}\label{sitab:numeric}
\end{table}

\begin{table}[H]
\centering
\begin{tabular}{||p{1.5cm}|p{1.5cm}|p{1.5cm}|p{1.5cm}|p{1.5cm}|p{1.5cm}|p{1.5cm}|p{1.5cm}||}
 \hline\hline
 $a_{0v}$ & $a_{1v}$ & $a_{2v}$ & $a_{0s}$ & $a_{1s}$ & $a_{2s}$ & $\rho^{s}_{a}$ & $\rho^{s}_{b}$ \\ [0.5ex] 
 \hline
 0.1 & 0.1 & 8.0 & 0.5 & 0.5 & 8.0 & 2.5 & 0.2\\ [1ex] 
 \hline\hline
 $a^{ss}_{00}$ & $a^{ss}_{12}$ & $a^{ss}_{21}$ & $a^{ss}_{22}$ & $a^{vs}_{00}$ & $a^{vs}_{12}$ & $a^{vs}_{21}$ & $a^{vs}_{22}$\\ [0.5ex] 
 \hline
 232.0 & -85.1 & - & 7.0 & 0.34 & 1.1 & - & 8.0\\ [1ex] 
  \hline\hline
 $a^{sv}_{00}$ & $a^{sv}_{12}$ & $a^{sv}_{21}$ & $a^{sv}_{22}$ & $a^{vv}_{00}$ & $a^{vv}_{12}$ & $a^{vv}_{21}$ & $a^{vv}_{22}$\\ [0.5ex] 
 \hline
 - & - & - & - & - & - & - & - \\ [1ex] 
 \hline\hline
 $\epsilon_\rho$ & $\epsilon_\phi$ & $a_0$ & $a_{1}$ & $b_{0}$ & $b_{1}$ & $c_{0}$ & $\sigma$ \\ [0.5ex] 
 \hline
 5.0 & 35.0 & 400 & 500 & - & - & 300 & 0.2 \\ [1ex] 
 \hline\hline
  $M_{\phi}$ & $M^{v}_{\rho}$ & $M^{s}_{\rho}$ & $M_{\text{surf}}$ & - & - & - & -\\ [0.5ex] 
 \hline
 0.05 & 1.0 & 1.0 & - & - & - & - & - \\ [1ex] 
 \hline\hline
\end{tabular}
\caption{List of free energy parameters used.}
% \label{tab:thermo}\refstepcounter{sitab}\label{sitab:thermo}
\end{table}
\vspace*{\fill}
\clearpage

\clearpage
\section*{Supporting Movie}

\noindent\textbf{Movie S1.} \textit{In situ} bright-field TEM image sequence of the region shown in Figure~1 of the main text (the same cropped field of view) at 800\,$^{\circ}$C from 800 to 2500~s, recorded every 5~s. The secondary front enters from the left near 1180~s and passes through the supported Pt nanoparticles, which hold their positions as it passes.